\documentclass[twocolumn,twocolappendix]{aastex701}

\usepackage{xcolor}

\newcommand{\mytilde}{\raise.19ex\hbox{$\scriptstyle\sim$}}
\newcommand{\msun}{M_\odot}
\newcommand{\actclfull}{ACT-CL~J0330.9$-$5228}
\newcommand{\actcl}{ACT0330.9}   
\newcommand{\aell}{A3128-NE}     

\shorttitle{Roman Weak Lensing of the Abell 3128 Field}
\shortauthors{Finner}

\begin{document}

\title{Weak Lensing with the Nancy Grace Roman Space Telescope: Disentangling Abell 3128 from the Background Clusters along the Line of Sight}

\author[0000-0002-4462-0709]{Kyle Finner}
\affiliation{IPAC, California Institute of Technology, 1200 E California Blvd., Pasadena, CA 91125, USA}
\email{kfinner@caltech.edu}

\begin{abstract}
We present the first weak-lensing (WL) analysis with the Wide Field Instrument of the Nancy Grace Roman Space Telescope. Commissioning observations of a 0.49 deg$^2$ field centered on the nearby cluster Abell 3128 ($z=0.06$) yield $\sim$117 WL sources arcmin$^{-2}$ from $\sim$58 minutes of F158 observations. We develop and test two independent point spread function (PSF) models. Both reproduce the PSF well, with a median residual ellipticity of $\leq2.3\times10^{-4}$ and an rms of 0.003 per component for stars excluded from the models. We create WL convergence maps covering the full field and show that the field is a superposition of structures including Abell 3128 ($z=0.06$), ACT-CL~J0330.9$-$5228 at $z=0.44$, ACT-CL~J0329.8$-$5215 and ACT-CL~J0330.3$-$5249 at $z\approx0.6$, and three optically selected clusters at $0.45\lesssim z\lesssim0.79$. We isolate three redshift planes by modeling all massive structures simultaneously and subtracting their contributions to the other planes. The mass maps for each cluster agree with galaxy luminosity maps from Euclid photometric redshifts and with X-ray emission. Our maps show that the mass of Abell 3128 peaks on its brightest cluster galaxy, extends toward bright members to the east, and has a second concentration on a luminous elliptical galaxy with X-ray emission. The halo of Abell 3128 has $M_{200c}=2.6^{+0.4}_{-0.3}\times10^{14}\ \msun$ and ACT-CL~J0330.9$-$5228 has $M_{200c}=9.0^{+0.7}_{-0.6}\times10^{14}\ \msun$. This work demonstrates that Roman's combination of depth, resolution, and wide field of view will greatly advance WL studies of galaxy clusters, and that its high density of distant background galaxies enables tomographic mass mapping of individual lines of sight.
\end{abstract}


\section{Introduction} \label{sec:intro}
Weak gravitational lensing (WL) measures the projected mass distribution without assumptions about the dynamical state or the baryon content of a system \citep[e.g.,][]{2001bartelmann, 2020umetsu}. Its precision is limited by the number density of background galaxies with well-measured shapes. From the ground, seeing limits the source density to \mytilde10--30 arcmin$^{-2}$ \citep[e.g.,][]{2007miyazaki, 2021oguri}. Imaging from space resolves many more galaxies, and the near-infrared (NIR) is particularly efficient because distant galaxies are bright and more regular in shape at these wavelengths \citep{2018lee, 2018schrabback, 2023cfinner, 2026finner}. However, the small fields of view of the Hubble Space Telescope (HST) and the James Webb Space Telescope (JWST) restrict such analyses to cluster cores and small deep fields \citep[e.g.,][]{2023afinner, 2025cha, 2026scofield}.

\begin{figure*}
\centering
\includegraphics[height=0.72\textheight]{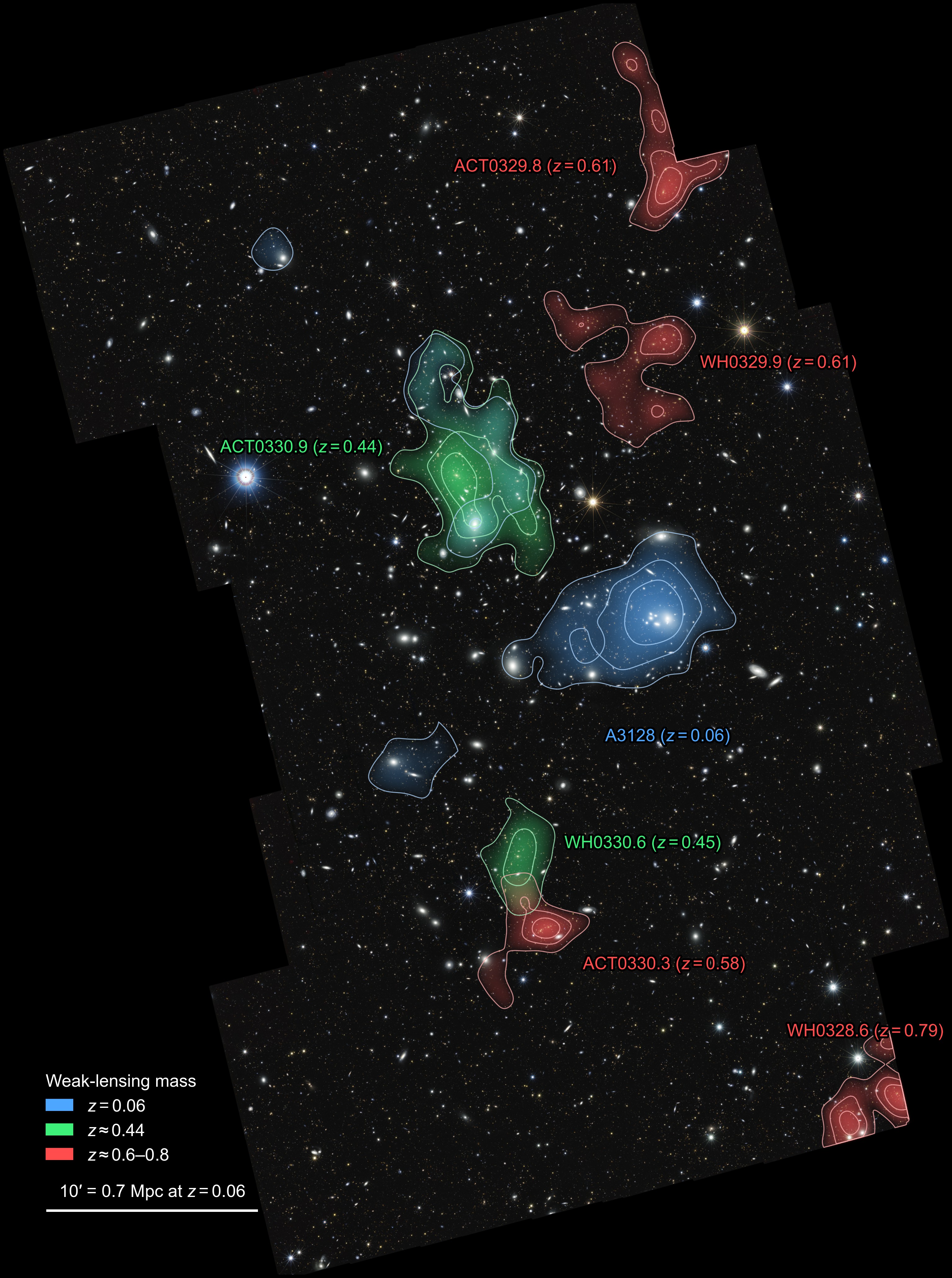}
\caption{Roman Wide Field Instrument color image of the Abell 3128 field (F213, F158, F146, F106, and F062), with the weak-lensing mass in three redshift layers added in false color. The mosaic covers 0.49 deg$^2$ ($45\arcmin\times60\arcmin$) and is shown at $0\farcs88$ per pixel, 16 times coarser than the mosaic pixels. North is up and east is left. Blue is the convergence at $z=0.06$, from all sources after subtracting the model shear of the halos at $z\geq0.43$. Green ($z\approx0.44$) and red ($z\approx0.6$--0.8) are from the sources behind $z=0.44$ after subtracting the model shear of Abell 3128 and of the halos in the other background layer. The layers are therefore separated using the model (Section \ref{sec:mass}; Table \ref{tab:halos}). Each layer is smoothed with a $20\arcsec$ Gaussian and shown starting from $\kappa=0.004$ to its maximum. We show the regions whose peak $S/N$ is $\gtrsim$ 4.}
\label{fig:layers}
\end{figure*}

The Nancy Grace Roman Space Telescope \citep{2015spergel, 2019akeson} combines HST-like resolution in the NIR with a 0.28 deg$^2$ field of view. WL is a central probe of its cosmological program \citep{2021eifler}, and its WL requirements were validated with image simulations \citep{2021troxel}. The commissioning observations analyzed here are a first test of these expectations on real data.

Abell 3128 (hereafter A3128; $z=0.060$; \citealt{1989abell, 2006fleenor}) is a rich cluster in the Horologium-Reticulum supercluster \citep{2005fleenor}. Its X-ray emission is double peaked \citep{2002rose}, and \cite{2007werner} showed that the northeast peak is a massive cluster at $z=0.44$ seen in projection. This cluster has since been detected through the Sunyaev-Zel'dovich (SZ) effect by the Atacama Cosmology Telescope \citep[ACT;][]{2010menanteau, 2021hilton, 2026aguena}, the South Pole Telescope \citep[SPT;][]{2015bleem}, and Planck \citep{2016planck_psz2}. We refer to it by its ACT name, \actclfull\ (hereafter \actcl). \cite{2015mccleary} analyzed the field with WL from the Dark Energy Camera (DECam), using photometric redshifts to isolate the signal of the background cluster, and reported $M_{200}\approx1\times10^{15}\ \msun$ for A3128. The line of sight is thus a natural test case for separating overlapping structures, which requires a high source density and redshift information for the sources.

In this work, we present a WL analysis of the A3128 field with Roman. Figure \ref{fig:layers} shows the color image of the field and the mass that we detect in three redshift layers. We adopt a flat $\Lambda$CDM cosmology with $h=0.7$ and $\Omega_m=0.3$, in which $1\arcmin$ is \mytilde70 kpc at the redshift of A3128. $M_{200c}$ and $M_{500c}$ are the masses within the radii at which the mean density is 200 and 500 times the critical density, and $M_{500c}$ is converted from $M_{200c}$ with the concentration of \cite{2008duffy}. Magnitudes are in the AB system.

\section{Data and Methods} \label{sec:methods}
\subsection{Roman Imaging and Ancillary Data} \label{sec:roman}
The A3128 field was observed with the Roman Wide Field Instrument (WFI) on 2026 October 26 and 27 in commissioning program 1061. The program has 18 dithered exposures in each of F106, F146, F158, and F213 and 36 in F062. Each F158 exposure is 193 s, and a position in the mosaic is covered by a median of 10 exposures. We retrieved the calibrated level 2 exposures from the Mikulski Archive for Space Telescopes and processed them with the \texttt{romancal} mosaic pipeline \citep{2026romancal} onto a grid of $0\farcs055$ pixels. During the processing, we corrected each exposure for a repeatable background pattern in detector coordinates (Appendix \ref{app:reduction}). The total area suitable for WL is 1753 arcmin$^2$ (0.49 deg$^2$).

We detected objects in the F158 mosaic with \textsc{SExtractor} \citep{1996bertin} dual-image mode, using the weight image for detection and the rms image for measurement. We set \texttt{DETECT\_MINAREA} to 10 pixels and \texttt{DETECT\_THRESH} to $1.5\sigma$ and filter the image with a Gaussian of 3 pixel FWHM before detection. For deblending, we set \texttt{DEBLEND\_NTHRESH} to 32 and \texttt{DEBLEND\_MINCONT} to 0.005. The background is estimated with a \texttt{BACK\_SIZE} of 128 pixels, and the photometry uses a local background with a \texttt{BACKPHOTO\_THICK} of 48 pixels. This yields 472,783 objects, or 270 arcmin$^{-2}$.

The field lies within the Euclid Wide Survey \citep{2022scaramella}, and we matched the detections to the Euclid Data Release 1 catalog \citep{2026aussel, 2026kummel, 2026esa} within $0\farcs3$ to obtain photometric redshifts \citep[photo-$z$;][]{2026hartley}. Of the galaxies that pass our shape cuts (Section \ref{sec:selection}), 82\% have a usable photo-$z$ at F158 $<24$, 52\% at $24<\mathrm{F158}<25$, and 15\% at $25<\mathrm{F158}<26$.

The hot gas of a cluster emits X-rays, so X-ray imaging offers an additional tracer of massive overdensities. In this work, we compare X-ray images with the mass maps to test whether the lensing peaks coincide with gas and to locate the gas relative to the mass (Section \ref{sec:multiwavelength}). We use two archival XMM-Newton observations (ObsIDs 0400130101 and 0400130201; \citealt{2007werner}), combined into an exposure-corrected 0.5--2 keV mosaic. For coverage outside the XMM-Newton footprint, we use the eROSITA eRASS1 images \citep{2021predehl, 2024merloni}.

\subsection{PSF Model and Galaxy Shapes} \label{sec:psf}
The point spread function (PSF) at a given position of the mosaic is a stack of exposures taken at different detector positions. Following \cite{2007jee}, we model it with a principal component analysis (PCA) of the star images in the individual exposures, one for each of the 18 detectors, and stack the models of all exposures that cover a position \citep[e.g.,][]{2017finner, 2020finner, 2023afinner, 2023cfinner}. The model must account for the undersampling of the PSF by the $0\farcs11$ pixels, which we describe in Appendices \ref{app:psf} and \ref{app:undersampling}.

We validate this model with an independent one that is built directly from stars in the mosaic. In this star-based model, the PSF at a given position is the Gaussian-weighted ($\sigma=1\farcm5$) mean of the images of the 40 nearest of 2330 unsaturated stars with $19<\mathrm{F158}<22.5$.

\begin{figure*}
\centering
\includegraphics[width=0.34\textwidth]{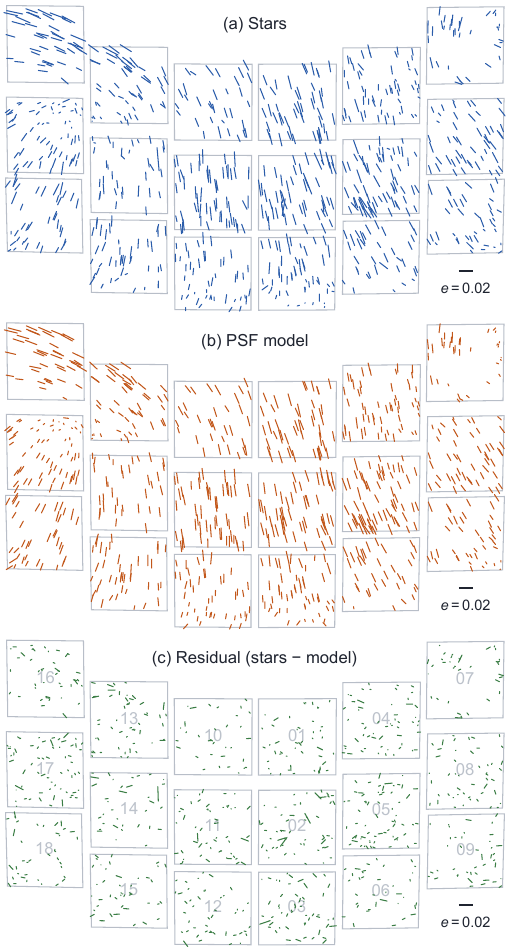}\hfill
\includegraphics[width=0.635\textwidth]{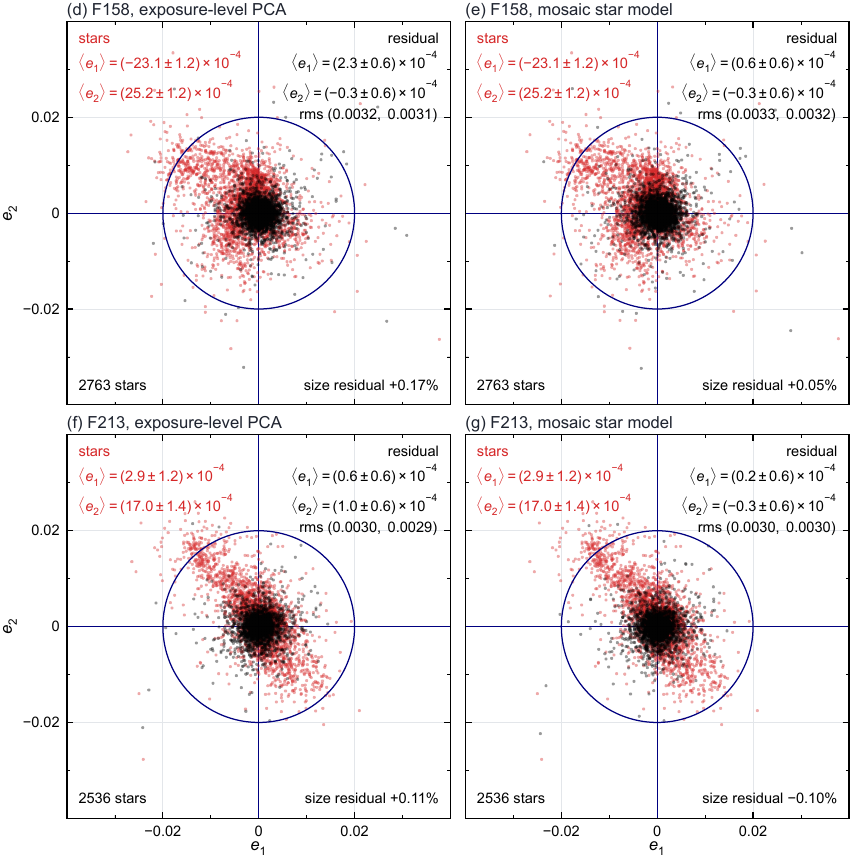}
\caption{PSF of the Roman WFI in F158 and tests of the two PSF models. \textit{(a)} Ellipticities of the 843 stars in one of the 18 F158 exposures over the focal plane. \textit{(b)} PCA model at the same stars. \textit{(c)} Residual (stars $-$ model). Detectors WFI01--WFI18 are labeled in panel c. \textit{(d--g)} Ellipticity of stars in the mosaics (red) and the residual after subtracting the PSF model (black) for F158 \textit{(d, e)} and F213 \textit{(f, g)}. \textit{(d, f)} The stacked exposure-level PCA model, which is used for the F158 shape measurement, evaluated for stars excluded from the model. \textit{(e, g)} The star-based mosaic model, which is used for validation. Mean values are medians with uncertainties $\sigma/\sqrt{N}$, and the size residual is the median fractional difference in the second-moment size of stars and model. Ellipticities are from quadrupole moments with a Gaussian weight of $\sigma=0\farcs165$.}
\label{fig:psf}
\end{figure*}

Figure \ref{fig:psf} shows the PSF ellipticity pattern of one exposure over the focal plane (a--c) and compares both models with the stars of the mosaics (d--g). The pattern is coherent across the 18 detectors, with ellipticities up to \mytilde0.03. The residual ellipticity of stars that are excluded from the model has an rms of 0.003 per component for both models, and the median residuals are $\leq2.3\times10^{-4}$. The $\rho$ statistics \citep{2010rowe, 2016jarvis} of both models are below $2\times10^{-6}$ at all separations from $0\farcm3$ to $40\arcmin$ (Appendix \ref{app:psf}). We analyze the ellipticity and size patterns of the PSF and find them to be stable over the 64 minutes spanned by the F158 exposures.

We measure galaxy shapes by fitting a PSF-convolved elliptical Gaussian to each galaxy \citep{2013jee, 2017finner, 2020finner}. We write the ellipticity as $e=e_1+ie_2$, with $e_1=|e|\cos2\theta$ and $e_2=|e|\sin2\theta$, where $|e|=(a-b)/(a+b)$ for semi-axes $a$ and $b$, and $\theta$ is the angle of the major axis from the $+x$ (west) axis of the north-up mosaic. Around a given point, the tangential component $e_+=-(e_1\cos2\phi+e_2\sin2\phi)$ carries the lensing signal, and the cross component $e_\times=e_1\sin2\phi-e_2\cos2\phi$ should be zero, where $\phi$ is the position angle of the galaxy around that point.

We find that shapes measured with the two different PSF models have a correlation coefficient of 0.9995 for the 217,229 galaxies that pass our shape criteria. Furthermore, the difference of the two PSF models only leads to variations in the cluster masses of up to 0.03 dex. Since the F213 PSF is broader and less undersampled than the F158 PSF, we perform an independent PSF modeling and WL analysis of the F213 mosaic (Appendix \ref{app:psf}).

We calibrate the galaxy shape measurements with the Shapes From Iterative Training technique (SFIT; \citealt{2013jee}; HyeongHan et al., in preparation), which uses image simulations that are matched to the data and processed in the same way. The factor $\mathcal{M}$ by which an ellipticity is multiplied to recover the shear depends on the size of the galaxy relative to the PSF and has a mean of $1.17\pm0.01$ over our sources (Appendix \ref{app:calibration}). This uncertainty changes the cluster masses by less than 0.01 dex.

\subsection{Source Selection} \label{sec:selection}
We select galaxies with converged fits, ellipticity uncertainty $\delta e<0.3$, $e<0.9$, $S/N>5$, $20<\mathrm{F158}<26.5$, and a half-light radius larger than 1.2 times that of stars, and we remove objects that the Euclid catalog flags as point-like or spurious (1.6\%). These criteria prevent spurious and poorly fit sources from entering our shape catalog \citep[e.g.,][]{2025finner}. We keep galaxies with photo-$z\geq0.21$ and galaxies fainter than F158 $=24$ without a photo-$z$. This gives 205,378 sources, or 117 arcmin$^{-2}$.

The 59\% of sources without a photo-$z$ are assigned a single effective redshift of $z=1.13$, derived from the faintest galaxies with photo-$z$s. Replacing it with a redshift distribution from JWST deep fields changes the halo masses by at most 0.03 dex (Appendix \ref{app:calibration}).

\subsection{Mass Maps and Multi-halo Fit} \label{sec:mass}
We reconstruct the convergence, $\kappa$, with \textsc{FIATMAP} \citep{2006wittman, 2023wittman}, which sums the tangential ellipticity of the source galaxies around each pixel with a weight that is set by an inner and an outer radius \citep[cf.][]{1997fischer}. We use radii set to $90\arcsec$ and $1080\arcsec$ for the low-redshift map and $45\arcsec$ and $360\arcsec$ for the other maps (high-redshift and all sources). 

We bootstrap resample the source catalog and generate 1000 realizations of the mass maps. From the bootstrap realizations, we calculate the standard deviation and divide the convergence by it to derive a $S/N$ map. We also calculate the peak position uncertainties by finding the radii that contain 68\% of the bootstrap peak positions relative to the given peak in the convergence map.

The A3128 field contains massive overdensities at various distances along the line of sight. The high number density of galaxies that Roman provides is beneficial for tomographic mass mapping. However, even with Roman source density, the signal to noise of tomographic bins is small. Therefore, to isolate the overdensities in mass maps at different redshift planes, we create mass density models of each plane. Most source galaxies lie behind all of the structure in the field, so each is sheared by mass at several redshifts. Following \cite{2017finner}, we perform a simultaneous multi-halo fit by comparing the reduced shear of the model, $g=\gamma/(1-\kappa)$ for shear $\gamma$, of a sum of Navarro-Frenk-White \citep[NFW;][]{1997navarro, 2000wright} halos with both ellipticity components of every source,
\begin{equation}
\chi^2 = \sum_{i,j} \frac{\left(e_{i,j} - g_{i,j}\right)^2}{\sigma_{SN}^2+\delta e_{i}^2},
\label{eq:chi2}
\end{equation}
where $i$ runs over galaxies, $j$ over the two components, and $\sigma_{SN}=0.26$ is the shape noise. The shear of each halo is scaled by the lensing efficiency of each source, $\beta=D_{ls}/D_s$, where $D_s$ and $D_{ls}$ are the angular diameter distances to the source and from the halo to the source. Concentrations follow the concentration-mass relation of \cite{2008duffy}, and the centers are fixed to the brightest galaxies. We exclude sources within 0.25 Mpc of the halos at $z\geq0.43$ and within $1\arcmin$ of the center of A3128 to limit miscentering effects.

We use these models to separate the redshift layers into a low-redshift and high-redshift map. For the low-redshift map, we subtract the model shear of all halos at $z\geq0.43$ from every source. For the high-redshift map, we select the 191,822 sources behind $z=0.44$ and subtract the model shear of A3128. For Figure \ref{fig:layers}, we split the high-redshift map into layers at $z\approx0.44$ and $z\approx0.6$--0.8 by also subtracting the model shear of the halos in the other layer.

\section{Results} \label{sec:results}
\subsection{Structures along the Line of Sight} \label{sec:structures}
\begin{figure*}
\centering
\includegraphics[width=0.82\textwidth]{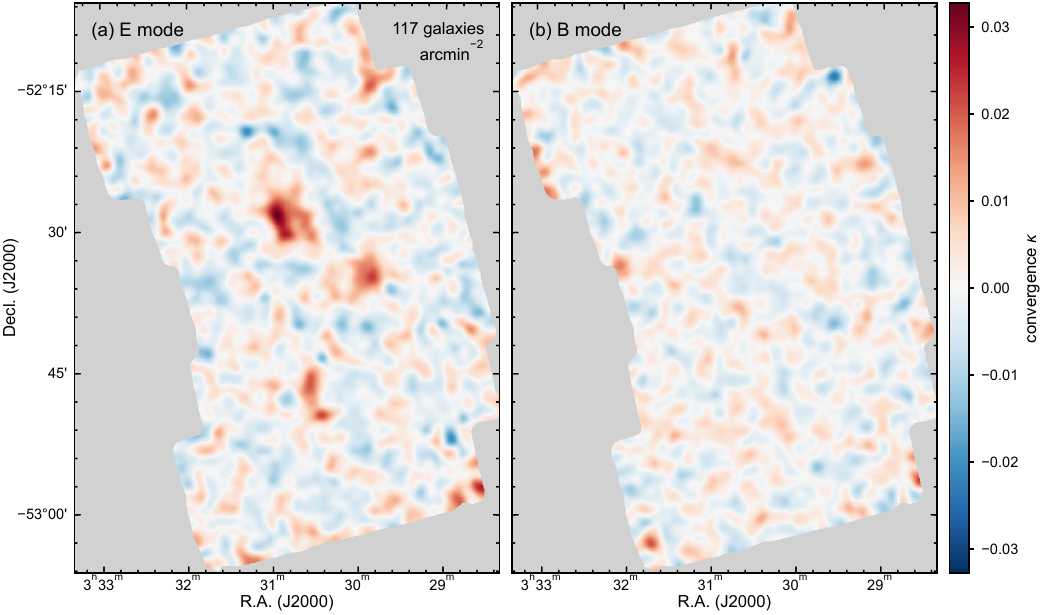}\\[4pt]
\includegraphics[width=0.41\textwidth]{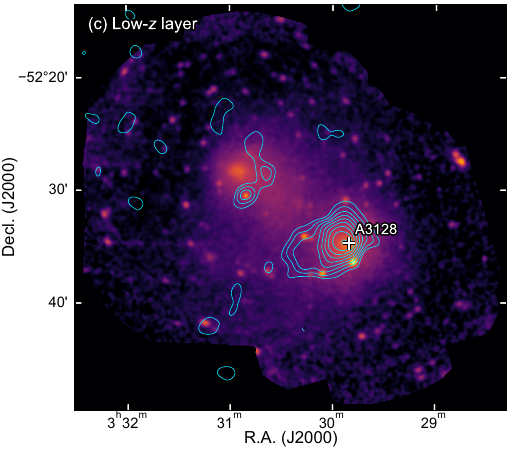}
\includegraphics[width=0.41\textwidth]{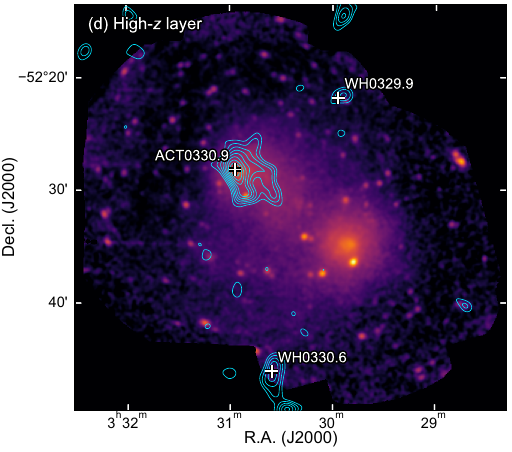}
\caption{\textit{(a)} Convergence reconstructed from all 205,378 sources (117 arcmin$^{-2}$), with no model shear subtracted and no redshift selection. \textit{(b)} The corresponding B-mode map on the same color scale. Both maps are smoothed with a $20\arcsec$ Gaussian. \textit{(c, d)} XMM-Newton EPIC 0.5--2 keV image with contours of the significance of the low-redshift \textit{(c)} and high-redshift \textit{(d)} convergence (Section \ref{sec:mass}), from $S/N=3$ in steps of 1. Crosses mark the BCGs of the structures in each redshift layer.}
\label{fig:maps}
\end{figure*}

We first map the field without a model. Figure \ref{fig:maps}a shows the convergence derived using all 205,378 source galaxies. It is the sum of the lensing by the structures at all redshifts, and its highest peaks are \actcl\ ($\kappa=0.033$), a peak at the southwest edge of the field ($\kappa=0.025$), and A3128 ($\kappa=0.023$). The B mode (Figure \ref{fig:maps}b), which lensing does not produce, is made by rotating the ellipticities by $45\arcdeg$ and measures the noise and residual systematics of the map. For the majority of the field, the B-mode has an rms of 0.0037, one-tenth of the highest peaks.

Since this map shows the full line of sight lensing signal, we turn to the maps of the redshift layers, in which the model shear of the structures at the other redshifts has been subtracted (Section \ref{sec:mass}), to get a better understanding of the individual structures. In total, seven significant structures are detected (Figure \ref{fig:layers}; Table \ref{tab:halos}). They are A3128, \actcl, and five that we identify with clusters in published catalogs. Two are the SZ-selected clusters ACT-CL~J0329.8$-$5215 and ACT-CL~J0330.3$-$5249 \citep{2021hilton, 2026aguena}, and three are optically selected clusters of \cite{2024wen}. We abbreviate them as ACT0329.8, ACT0330.3, WH0330.6, WH0329.9, and WH0328.6. Our centers of the two ACT clusters are $0\farcm7$ and $0\farcm8$ from their SZ positions, and the three optical clusters have no counterparts in the SZ catalogs or in the MCXC X-ray catalog \citep{2011piffaretti, 2015bleem, 2016planck_psz2, 2021hilton, 2026aguena}. 

\begin{deluxetable*}{llcccc}
\tabletypesize{\footnotesize}
\tablewidth{0pt}
\tablecaption{Halos in the joint NFW fit \label{tab:halos}}
\tablehead{\colhead{Halo} & \colhead{Catalog name} & \colhead{R.A., Decl. (J2000)} & \colhead{$z$} & \colhead{$M_{200c}$} & \colhead{$M_{500c}$}}
\startdata
A3128 & Abell 3128 & 52.4607, $-$52.5794 & 0.060 & $2.59^{+0.39}_{-0.34}$ & $1.78^{+0.26}_{-0.23}$ \\
\actcl & \actclfull & 52.7373, $-$52.4703 & 0.440 & $9.04^{+0.65}_{-0.61}$ & $5.84^{+0.41}_{-0.39}$ \\
\actcl\ west & N/A & 52.6438, $-$52.5153 & 0.44\tablenotemark{a} & $1.82^{+0.40}_{-0.33}$ & $1.21^{+0.26}_{-0.22}$ \\
WH0330.6 & J033035.8$-$524609 & 52.6489, $-$52.7691 & 0.45\tablenotemark{b} & $2.28^{+0.42}_{-0.35}$ & $1.52^{+0.27}_{-0.23}$ \\
ACT0330.3 & ACT-CL~J0330.3$-$5249 & 52.6175, $-$52.8274 & 0.58\tablenotemark{b} & $1.87^{+0.47}_{-0.38}$ & $1.23^{+0.30}_{-0.24}$ \\
ACT0329.8 & ACT-CL~J0329.8$-$5215 & 52.4784, $-$52.2445 & 0.61\tablenotemark{b} & $1.50^{+0.52}_{-0.38}$ & $0.99^{+0.34}_{-0.25}$ \\
WH0329.9 & J032956.8$-$522151 & 52.4866, $-$52.3641 & 0.61\tablenotemark{b} & $1.77^{+0.45}_{-0.36}$ & $1.17^{+0.29}_{-0.23}$ \\
WH0328.6\tablenotemark{c} & J032834.1$-$525816 & 52.1476, $-$52.9489 & 0.79\tablenotemark{b} & $10.01^{+1.75}_{-1.49}$ & $6.29^{+1.07}_{-0.92}$ \\
\enddata
\tablenotetext{a}{Fit at the redshift of \actcl. The brightest galaxy has a spectroscopic redshift of 0.4348 \citep{2007martini}.}
\tablenotetext{b}{Photometric redshifts from literature \citep{2021hilton, 2026aguena, 2024wen}.}
\tablenotetext{c}{Detected at the edge of the field, where the mass is likely overestimated (Section \ref{sec:literature}).}
\tablecomments{Masses are in $10^{14}\ \msun$. The centers are the brightest galaxies. Uncertainties are statistical only. }
\end{deluxetable*}



\subsection{The Mass Distribution of Abell 3128} \label{sec:a3128}
\begin{figure*}
\centering
\includegraphics[width=0.92\textwidth]{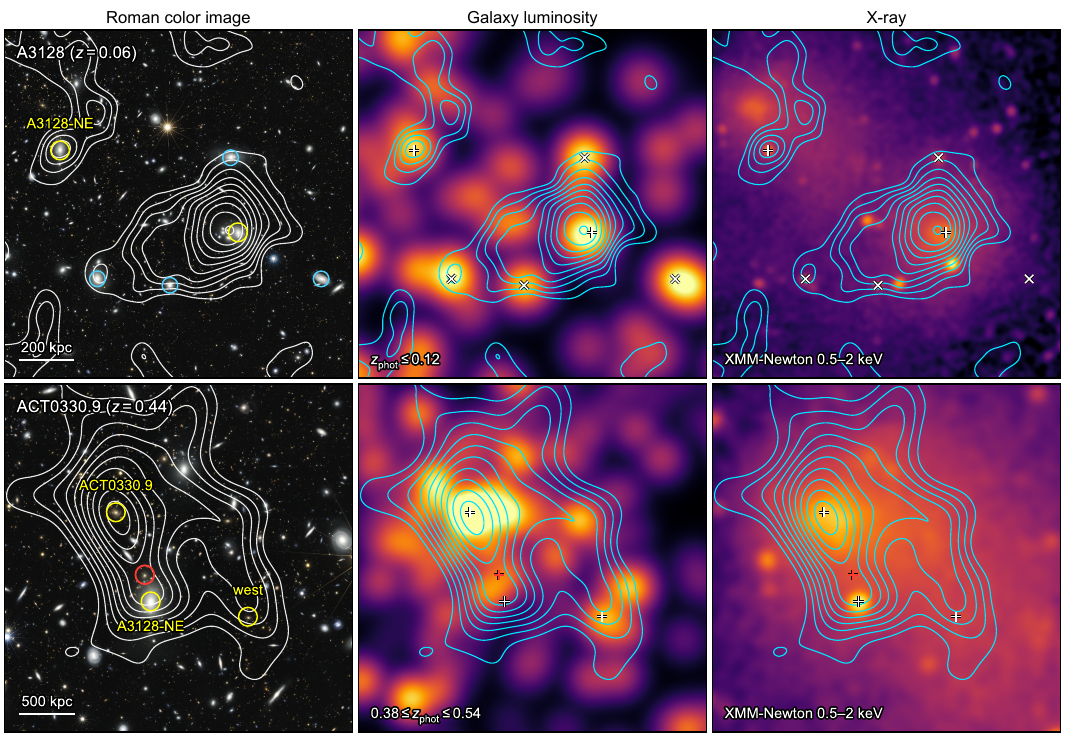}
\caption{Close-ups of A3128 (top) and \actcl\ (bottom). Left: Roman color image. Middle: F158 luminosity density of the galaxies in the photo-$z$ slice given in the panel, smoothed with a Gaussian of $45\arcsec$ for A3128 and $20\arcsec$ for \actcl. Right: XMM-Newton 0.5--2 keV image, smoothed with an $8\arcsec$ Gaussian. The contours show the significance of the convergence, from $S/N=2$ in steps of 1, from the low-redshift map for A3128 and from the high-redshift map for \actcl. Yellow circles mark the BCGs, \aell\ (in both rows), and the brightest galaxy of the western substructure of \actcl. Blue circles mark the other bright A3128 galaxies in the top panel. The red circle in the bottom row marks the elliptical galaxy with a photo-$z$ of 0.34 that lies $41\arcsec$ north of \aell\ (Section \ref{sec:actcl}). In the other panels, plus signs mark the galaxies with yellow and red circles, in the same colors, and crosses those with blue circles. North is up and east is left.}
\label{fig:closeMain}
\end{figure*}

A3128 dominates the low-redshift map, where it is detected at $S/N=11.2$ (the blue layer of Figure \ref{fig:layers}; top row of Figure \ref{fig:closeMain}). Its mass peak is $0\farcm37$ (26 kpc) from the brightest cluster galaxy (BCG), similar to the centroid uncertainty of $0\farcm36$. The mass distribution extends eastward along a chain of bright cluster galaxies.

Additional mass concentrations at $z\approx0.06$ are found throughout the low-redshift map. A second mass concentration ($S/N=5.7$), $10\arcmin$ (0.7 Mpc) east-northeast of the BCG, is centered on a luminous elliptical galaxy at the redshift of A3128. We refer to this galaxy and to the mass concentration around it as \aell. This galaxy coincides with a peak of the X-ray emission (Figure \ref{fig:maps}c). Its Chandra luminosity is about ten times what the X-ray binaries of a galaxy this bright would produce, which indicates that the galaxy has kept a halo of hot gas \citep{2003smith}. In addition, lensing signal is found following the bright cluster galaxies to the southeast of A3128, to the north, and to the south (see blue highlights in Figure \ref{fig:layers}).

Since the low-redshift map depends on the model of the background halos, we validate the method by creating a map containing only the 8810 sources with $0.06<\mathrm{photo}$-$z<0.5$, most of which lie between A3128 and the $z\geq0.43$ structures and can be lensed only by A3128. We find that A3128 is the most significant peak ($S/N=3.6$) in the map and that the tangential shear calculated around the more distant structures is consistent with zero, as expected for sources in front of them.

From our multi-halo fit, we find that the halo centered on the BCG has $M_{200c}=2.6^{+0.4}_{-0.3}\times10^{14}\ \msun$ (Table \ref{tab:halos}) when using the \cite{2008duffy} relation. This is lower than the published WL mass of A3128 \citep{2015mccleary}. The two values are not directly comparable, and we show in Section \ref{sec:literature} that the background clusters account for much of the difference. With a free concentration, it has $c_{200}=4.7\pm1.0$ and $M_{200c}=2.3^{+0.5}_{-0.4}\times10^{14}\ \msun$, consistent with the \cite{2008duffy} relation. The surface density of sources rises by at most 16\% toward the BCG, so dilution of the shear by unrecognized cluster members would lower the mass by less than 0.03 dex.

\subsection{\texorpdfstring{\actcl}{ACT0330.9} and the Structures at \texorpdfstring{$z\geq0.43$}{z >= 0.43}} \label{sec:actcl}
The high-redshift map (the green and red layers of Figure \ref{fig:layers}) is dominated by \actcl. It is the most massive structure in the field, with $M_{200c}=9.0^{+0.7}_{-0.6}\times10^{14}\ \msun$, more than three times the mass of A3128 in front of it (bottom row of Figure \ref{fig:closeMain}). Its mass peak is $0\farcm11$ from the BCG and $0\farcm35$ from the X-ray peak. The mass distribution is elongated, and a substructure $4\arcmin$ (1.4 Mpc) west-southwest of the BCG coincides with a luminous elliptical galaxy with a spectroscopic redshift of 0.4348 \citep[][as listed in the NASA/IPAC Extragalactic Database]{2007martini}. We include this west structure as a separate halo, because it otherwise leaves a spurious peak without galaxies in the low-redshift map. The sources with photo-$z<0.5$ show no signal at its position, which supports its assignment to the background.

Conversely, the high-redshift map contains a peak ($\kappa=0.028$, $S/N=8.9$) near \aell, which is $2\farcm5$ south-southwest of the \actcl\ BCG. The peak lies between \aell\ and an elliptical galaxy $41\arcsec$ to its north (red circle in Figure \ref{fig:closeMain}), about $20\arcsec$ from each. This galaxy has a photo-$z$ of $0.34^{+0.07}_{-0.06}$ and is one magnitude fainter than the BCG of \actcl. It may therefore contain mass of both A3128 and \actcl, and the two contributions cannot be separated with background sources alone (Section \ref{sec:tomography}).

The high-redshift map contains five more clusters (Figure \ref{fig:layers}; Appendix \ref{app:structures}). WH0330.6 ($S/N=6.8$) lies $18\arcmin$ south of \actcl\ at a similar redshift, $z\approx0.45$. The other four are at $0.58\leq z\leq0.79$. They are ACT0330.3 ($S/N=7.3$), which is $4\arcmin$ south of WH0330.6 in projection, ACT0329.8 and WH0329.9 ($S/N=6.2$ and 5.2) in the north of the field, and WH0328.6 ($S/N=4.6$) at its southwest edge. Each peak lies within $0\farcm55$ of the brightest galaxy that we adopt as its center. The halos have $M_{200c}=(1.5$--$2.3)\times10^{14}\ \msun$ (Table \ref{tab:halos}), except for WH0328.6, whose mass is not robust (Section \ref{sec:literature}).


\subsection{Tangential Shear Profiles} \label{sec:profiles}
\begin{figure*}
\centering
\includegraphics[width=\textwidth]{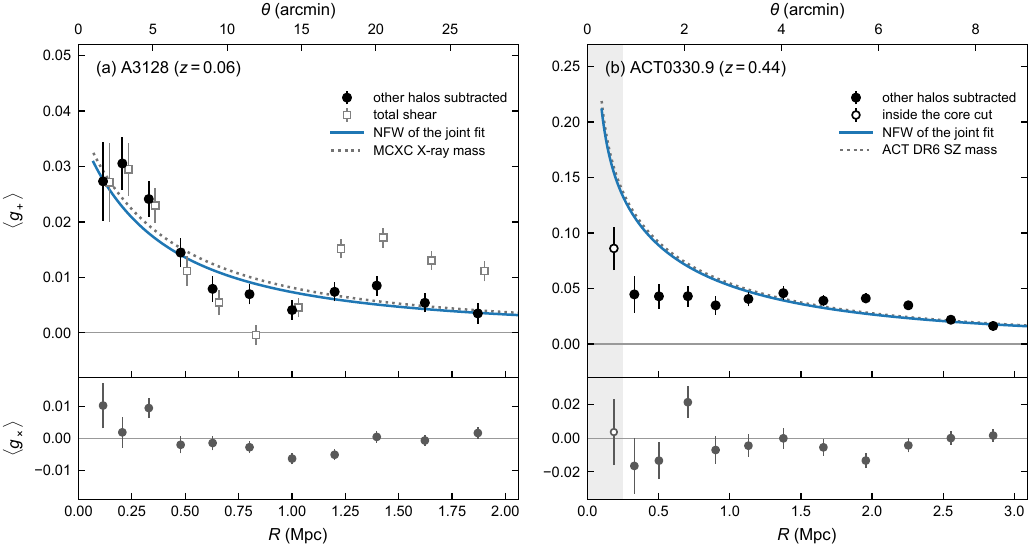}
\caption{Tangential (top) and cross (bottom) reduced shear profiles. \textit{(a)} A3128, centered on the BCG, from all sources. Filled circles show the shear after subtracting the model shear of the halos at $z\geq0.43$, and open squares the total shear with nothing subtracted (offset in radius for clarity). The solid line is the NFW halo of A3128 from the joint fit, and the dotted line a halo with the MCXC mass ($M_{500c}=2.1\times10^{14}\ \msun$; \citealt{2011piffaretti}), which is an upper bound for A3128 because its X-ray luminosity includes \actcl. \textit{(b)} \actcl, from the sources behind $z=0.44$ after subtracting all other halos. The solid line is the NFW halo of the joint fit, and the dotted line a halo with the ACT DR6 SZ mass ($M_{500c}=6.2\times10^{14}\ \msun$; \citealt{2026aguena}). The open circle lies inside the 0.25 Mpc core (shaded) that is excluded from the fits. Error bars include shape noise and measurement error only.}
\label{fig:profiles}
\end{figure*}

Figure \ref{fig:profiles} shows the tangential shear around A3128 (left) and \actcl\ (right). The structures overlap in projection, so the shear around one of them cannot be separated from that of the others without a model. For A3128, we show both the total shear along the line of sight and the shear after subtracting the model of the background halos. \actcl\ dominates the lensing signal at its position, and for it we show only the shear after the subtraction.

The total shear of A3128 shows a rise above the multi-halo fit model beyond 1 Mpc, where the background clusters lie (Section \ref{sec:literature}). The subtracted shear of A3128, however, follows the NFW model of the multi-halo fit. On the other hand, the profile of \actcl\ is flatter than its NFW halo, with the measured shear below the model within 1 Mpc and above it at 1.4--2 Mpc. We tested whether cluster members in the source catalog could dilute the shear near the center, but found that the surface density of sources does not rise toward the cluster. Alternatively, the flattening of the tangential shear may reflect low-redshift mass at \aell, the elongated, unrelaxed state of the cluster \citep{2007werner}, or both.

\subsection{Comparison with Galaxies and X-ray Emission} \label{sec:multiwavelength}
Galaxy clusters emit X-rays from the hot gas that fills them, and their galaxies are concentrated toward the cluster center. Both trace a cluster independently of lensing, so we compare them with the mass maps. We summed the F158 flux of galaxies in three photo-$z$ slices, at $z\leq0.12$, $0.38\leq z\leq0.54$, and $0.58\leq z\leq0.80$, and compared each luminosity map with the convergence of the matching layer. The pixel correlation coefficients are $+0.31$, $+0.38$, and $+0.30$, significant at $8\sigma$, $14\sigma$, and $10\sigma$ compared with convergence maps made from the same sources with randomly rotated ellipticities.

In the low-redshift slice, the convergence follows the A3128 BCG and its chain of bright galaxies to the east, and the second mass concentration coincides with \aell. In the $z\approx0.44$ slice, \actcl\ and WH0330.6 are among the brightest concentrations of light, and in the $z\approx0.7$ slice the light peaks at ACT0330.3, ACT0329.8, and WH0329.9.

The X-ray emission traces the same structures (Figure \ref{fig:maps}c, d). The gas of \actcl\ peaks $0\farcm35$ from its mass peak, and the second mass concentration of A3128 coincides with extended emission around \aell. Figure \ref{fig:closeMain} shows A3128 and \actcl\ on the color image, the luminosity map, and the X-ray image, and Appendix \ref{app:structures} shows the five other clusters in the same way.

\section{Discussion} \label{sec:discussion}
\subsection{Tomographic Separation} \label{sec:tomography}
In this field, the source galaxies are sheared by several structures, so the mass assigned to one structure depends on how the shear of the others is modeled. For this reason we fit all halos simultaneously and not one at a time. The separation of the layers uses the dependence of the lensing efficiency on source redshift \citep{1999hu, 2004taylor}. For a source at $z=1.13$, the efficiency $\beta$ is 0.93 for A3128 and 0.53 for a halo at $z=0.44$, and sources at $0.06<z<0.44$ are lensed only by A3128. We have photo-$z$s for 41\% of our sources, and the other 59\% share one effective redshift. The separation therefore also relies on the positions of the halos and on their different angular profiles. The 8810 sources in front of the $z\approx0.44$ structures are lensed only by A3128, but they are too few to constrain individual halos. The joint fit also gives the covariance of the fitted halo masses, which shows how strongly an error in one mass changes another. The masses of A3128 and \actcl, which are $12\arcmin$ apart, have a correlation coefficient of $-0.007$ and are therefore independent of each other.

Our ability to separate the lensing signal is weakest where halos at different redshifts overlap on the sky, and the clearest example is \aell\ next to \actcl. As a direct test, we used only the sources at $0.07<\mathrm{photo}$-$z<0.44$, which can be lensed by mass at \aell\ only if that mass is at $z=0.06$. Within 3 Mpc of the galaxy, they show $0.6\pm0.5$ times the shear that the fitted $z=0.06$ halo predicts. This is consistent both with the full halo and with no halo, so these sources cannot decide whether the convergence there belongs to A3128 or to \actcl.

A halo at \aell\ at $z=0.06$, added to the joint fit, has $M_{200c}=2.3^{+0.6}_{-0.5}\times10^{14}\ \msun$. It lowers the mass of \actcl\ to $M_{200c}=5.1^{+0.7}_{-0.6}\times10^{14}\ \msun$, and it lowers $\chi^2$ by 66 for one additional parameter. Moreover, the two masses are anticorrelated (correlation coefficient $-0.65$). A halo at the elliptical galaxy north of \aell\ (photo-$z=0.34$) improves the fit less. When both halos are included, the fit assigns $M_{200c}=2.3^{+0.6}_{-0.5}\times10^{14}\ \msun$ to \aell\ and no mass to the halo at $z=0.44$. This preference for $z=0.06$ comes from the shape of the shear profile and not from the source redshifts.

We do not adopt this halo, although it improves the fit, for three reasons.
\begin{enumerate}
\item No group is seen in X-rays. The fitted mass equals that of the A3128 halo itself, but the X-ray emission of the galaxy is that of the hot halo of a single galaxy \citep{2003smith}, and the diffuse emission next to it is at $z=0.44$ \citep{2007werner}.
\item The mass of \actcl\ would disagree with its SZ masses. With this halo it becomes $M_{500c}=3.3^{+0.4}_{-0.4}\times10^{14}\ \msun$, which is $2.7\sigma$ and $2.9\sigma$ below the ACT DR6 and SPT masses, whereas the baseline model agrees with them (Section \ref{sec:literature}).
\item The halo can absorb mass that belongs to \actcl. It is only $2\farcm5$ from the BCG of \actcl, which is elongated and has a shear profile that is flatter than an NFW profile (Section \ref{sec:profiles}).
\end{enumerate}

The convergence at \aell\ is therefore likely a combination of the halo of the galaxy and mass of \actcl\ that the single NFW halo does not describe. We regard the spread of the \actcl\ mass among the models that we tested (\mytilde0.25 dex) as a systematic uncertainty that acts mainly downward. Redshifts for the faint sources would break this degeneracy.

\subsection{Comparison with Previous Mass Estimates} \label{sec:literature}
Our mass of \actcl, $M_{500c}=5.8^{+0.4}_{-0.4}\times10^{14}\ \msun$, agrees with the SZ masses from ACT DR6, $6.2^{+1.1}_{-1.0}\times10^{14}\ \msun$ \citep{2026aguena}, and from SPT, $(6.7\pm1.1)\times10^{14}\ \msun$ \citep{2015bleem}. \cite{2015mccleary} found $M_{200}=(10.3\pm3.2)\times10^{14}\ \msun$ for this cluster in a joint fit with A3128, consistent with our $M_{200c}=9.0^{+0.7}_{-0.6}\times10^{14}\ \msun$. For ACT0329.8 and ACT0330.3, we find $M_{500c}=1.0^{+0.3}_{-0.3}$ and $1.2^{+0.3}_{-0.2}\times10^{14}\ \msun$, below the ACT DR6 values of $2.4^{+0.6}_{-0.5}$ and $2.7^{+0.6}_{-0.5}\times10^{14}\ \msun$. Both clusters are near the ACT detection limit ($S/N\approx5$), where SZ masses tend to scatter high, and each difference is below $3\sigma$ with our statistical uncertainties alone.

For A3128, the published masses are not directly comparable with ours. Our value is the mass of the halo centered on the BCG, with the background clusters modeled separately, and the earlier estimates treat the field as a single system at $z=0.06$. The MCXC mass, $M_{500c}=2.1\times10^{14}\ \msun$ \citep{2011piffaretti}, follows from the X-ray luminosity of the whole system placed at $z=0.06$. This luminosity includes the northeast peak, which belongs to \actcl, so the MCXC mass overestimates A3128. Our $M_{500c}=1.8^{+0.3}_{-0.2}\times10^{14}\ \msun$ is consistent with it. The DECam WL mass, $M_{200}=(10.0\pm2.3)\times10^{14}\ \msun$ \citep{2015mccleary}, is that of a single halo at the mass barycenter of their map, $4\arcmin$ east of the BCG.

For a proper comparison, we fit a single NFW halo at $z=0.06$ to our total shear. Centered on the BCG, it has $M_{200c}=3.4^{+0.4}_{-0.4}\times10^{14}\ \msun$. Centered on the DECam barycenter, it has $5.3^{+0.5}_{-0.5}\times10^{14}\ \msun$ from the sources in radial range $1\arcmin$--$28\arcmin$ and $7.0^{+0.7}_{-0.6}\times10^{14}\ \msun$ for $5\arcmin$--$28\arcmin$, which is below the DECam mass by 2.0 and 1.3 times its uncertainty. A single-halo analysis of our data therefore assigns 1.3 to 2.7 times as much mass to A3128 as the decomposition does. Figure \ref{fig:profiles}a demonstrates why a single halo overestimates the mass of A3128. At 1.1--2 Mpc from the BCG, the total shear is two to three times that of A3128 alone, because the background clusters lie at these separations and inflate the signal.

In the two-halo configuration of \cite{2015mccleary}, with A3128 at their barycenter and \actcl, we obtain $M_{200c}=(3.4$--$4.7)\times10^{14}\ \msun$ for A3128, against their $(11.5\pm1.7)\times10^{14}\ \msun$. They note that the division of mass between the two clusters is degenerate in their data. Their fit also extends to twice the radius of our field, into the surrounding supercluster, which we cannot test.

Finally, the mass of WH0328.6 is not robust because the cluster is at the edge of the field, where only one side of its shear field is measured. A cluster of this mass at $z\approx0.79$ would likely appear in the SZ catalogs, so our mass is probably overestimated. A second mass peak $2\farcm7$ away ($S/N=4.4$) has its own galaxies and X-ray emission, and modeling it as a separate halo lowers the mass of WH0328.6 by 0.1--0.2 dex without changing those of A3128 and \actcl.

\subsection{Implications for Roman Weak Lensing}
These commissioning data give a first look at Roman as a WL instrument. With a median of 1930 s of F158 integration, we robustly measure shapes for 117 galaxies arcmin$^{-2}$ over 0.49 deg$^2$. This is six times the source density of the deepest ground-based analysis of this field \citep{2015mccleary} and twice that of HST NIR imaging of the CANDELS fields \citep{2023cfinner, 2026finner}. JWST reaches a higher source density, \mytilde215 arcmin$^{-2}$ in SMACS~J0723.3$-$7327 \citep{2023afinner}, but over a field of a few arcminutes. The area would require \mytilde380 HST WFC3/IR pointings and is twice that of all five CANDELS fields.

The WFI is also well behaved for shape measurement. The PSF pattern is coherent across the 18 detectors and stable over the 64 minutes spanned by the F158 exposures. Two independent models of it agree, the residual ellipticity of individual stars has an rms of 0.003 per component, and the $\rho$ statistics are below $2\times10^{-6}$ from $0\farcm3$ to $40\arcmin$. The calibration factor of our shape measurement, $\mathcal{M}\approx1.17$ on average, is dominated by the smallest galaxies, whose sizes are comparable to the PSF, and it is well characterized by image simulations that use the measured PSF and noise of the mosaic.

The depth of the imaging also changes what can be detected in a single field with weak lensing. Clusters with $M_{500c}\approx1\times10^{14}\ \msun$ at $z\approx0.6$ (ACT0329.8 and ACT0330.3) are detected at $S/N>6$ from their lensing signal alone with Roman. Although this cluster field may be unusually crowded along the line of sight, it shows that at this depth clusters behind a nearby target can contribute to its lensing signal and may need to be modeled together with it.

The limiting factor of this analysis is source redshifts. Fifty-nine percent of our sources are too faint for Euclid photo-$z$s and are assigned a single effective redshift. Measuring redshifts for them is beyond the scope of this work. Their redshift distribution has only a small effect on the masses, but redshifts for individual galaxies would sharpen the separation of the layers where halos at different redshifts overlap on the sky. In the High Latitude Wide Area Survey \citep{2025rotac}, Roman's multiband imaging combined with deep optical photometry \citep[e.g., from Rubin;][]{2019ivezic} will provide them.

\section{Summary} \label{sec:conclusions}
We have presented the first WL analysis with the Roman WFI, using commissioning observations of the A3128 field.
\begin{itemize}
\item \textbf{Data.} F158 imaging with a median of \mytilde1900 s of integration provides 117 WL sources arcmin$^{-2}$ over 0.49 deg$^2$. Two independent PSF models give consistent shapes, and the F213 imaging gives a consistent mass map. The B mode of the map of all sources has an rms of one-tenth of the highest peaks.
\item \textbf{Structures.} The field contains at least seven lensing structures in three redshift layers, detected at $S/N=4.6$--11.8. Each coincides with a concentration of galaxies at its redshift. We modeled the superposition of multiple halos along the line of sight, which allows the mass at $z=0.06$ and at $z\geq0.43$ to be mapped separately.
\item \textbf{A3128.} The mass peaks on the BCG and extends toward the bright galaxies to the east. A second concentration, \aell, lies on a luminous elliptical with X-ray emission. The halo at the BCG has $M_{200c}=2.6^{+0.4}_{-0.3}\times10^{14}\ \msun$. A single halo fitted to the total shear, as in earlier analyses of this field, gives 1.3--2.7 times this mass. Centered as in the DECam analysis, it is within about $2\sigma$ of the DECam WL mass.
\item \textbf{\actclfull.} The cluster is elongated and has a western substructure. It has $M_{200c}=9.0^{+0.7}_{-0.6}\times10^{14}\ \msun$, and its $M_{500c}=5.8^{+0.4}_{-0.4}\times10^{14}\ \msun$ agrees with the ACT DR6 and SPT SZ masses. A $z=0.06$ halo at \aell\ would lower the mass by up to a factor of 1.8.
\end{itemize}
Structures along the line of sight add scatter to the WL masses of individual clusters \citep{2001hoekstra, 2011becker}, and halos that overlap in projection bias the stacked lensing signal of optically selected cluster samples \citep{2020sunayama}. Roman data can begin to reduce these effects. In this work, six times the source density of the deepest ground-based analysis of this field let us split the lensing signal by redshift and model A3128 and \actcl\ separately. Roman will allow such structures to be identified and modeled individually, over the full virial regions of clusters.

\begin{acknowledgments}
This work is based on observations made with the NASA Nancy Grace Roman Space Telescope. The data were obtained from the Mikulski Archive for Space Telescopes at the Space Telescope Science Institute, which is operated by the Association of Universities for Research in Astronomy, Inc., under NASA contract NAS5-26555 for Roman. These observations are associated with program 1061. This work has made use of the Data Release (DR1) data from the Euclid mission of the European Space Agency (ESA) \citep{2026esa}, obtained from the NASA/IPAC Infrared Science Archive (IRSA; MER catalog, DOI 10.26131/IRSA673; photo-$z$ catalog, DOI 10.26131/IRSA689; classification catalog, DOI 10.26131/IRSA687). This research has made use of the NASA/IPAC Infrared Science Archive, which is funded by the National Aeronautics and Space Administration and operated by the California Institute of Technology. Based on observations obtained with XMM-Newton, an ESA science mission with instruments and contributions directly funded by ESA Member States and NASA. This work is based on data from eROSITA, the soft X-ray instrument aboard SRG, a joint Russian-German science mission supported by the Russian Space Agency (Roskosmos), in the interests of the Russian Academy of Sciences represented by its Space Research Institute (IKI), and the Deutsches Zentrum f\"ur Luft- und Raumfahrt (DLR). The SRG spacecraft was built by Lavochkin Association (NPOL) and its subcontractors, and is operated by NPOL with support from the Max Planck Institute for Extraterrestrial Physics (MPE). The development and construction of the eROSITA X-ray instrument was led by MPE, with contributions from the Dr.\ Karl Remeis Observatory Bamberg \& ECAP (FAU Erlangen-Nuernberg), the University of Hamburg Observatory, the Leibniz Institute for Astrophysics Potsdam (AIP), and the Institute for Astronomy and Astrophysics of the University of T\"ubingen, with the support of DLR and the Max Planck Society. The Argelander Institute for Astronomy of the University of Bonn and the Ludwig Maximilians Universit\"at Munich also participated in the science preparation for eROSITA. The eROSITA data shown here were processed using the eSASS software system developed by the German eROSITA consortium. We used the ASTRODEEP-JWST catalog of the JADES fields \citep{2024merlin} and \textsc{GalSim} \citep{2015rowe}.
\end{acknowledgments}

\facilities{Roman(WFI), Euclid, XMM, eROSITA}

\software{astropy \citep{2013astropy, 2018astropy, 2022astropy}, SExtractor \citep{1996bertin}, SEP \citep{2016barbary}, romancal \citep{2026romancal}, \textsc{FIATMAP} \citep{2006wittman}, \textsc{GalSim} \citep{2015rowe}, NumPy \citep{2020harris}, SciPy \citep{2020virtanen}, Matplotlib \citep{2007hunter}, reproject \citep{2020robitaille}}

\appendix
\section{Background Pattern Correction} \label{app:reduction}
Each WFI detector shows a repeatable fractional background structure, mostly a gradient of 1--5\% of the sky, which the sky matching between overlapping exposures converts into level offsets. In mosaics made from the delivered exposures, the large-scale background varies by 8.6--18\% of the sky over the 5--95\% range.

We measured the zero-median pattern $T$ of each detector from all exposures, using the dithers to separate it from the sky, and determined from point sources observed at different detector positions whether it is added light or a variation in sensitivity. In the NIR filters, stellar fluxes depend on the pixel area $A$ more steeply than a correct flat field implies ($\propto A^{-1.6}$ instead of $A^{-1}$). We therefore divide each exposure by $R=(1+aT)(A/\bar A)^{-c}$ and subtract the remaining additive part of the pattern, with $a=0.27$ and $c=0.63$ for F158. The correction reduces the large-scale background variation of the F158 mosaic from 8.6\% to 1.2\% of the sky and the scatter of repeated stellar flux measurements from 0.95\% to 0.77\%. Galaxy ellipticities measured on mosaics with and without the sensitivity term correlate at 0.999.

\section{PSF Models and Tests} \label{app:psf}
Stars are selected from the stellar locus of the size--magnitude diagram, at a half-light radius of 2.45 pixels ($0\farcs135$). This gives 2763 unsaturated stars with $17.5<\mathrm{F158}<22.5$, of which the 2330 with $\mathrm{F158}>19$ are used for the star-based model and for the PSF tests, on a grid of $33\times33$ pixels.

For the exposure-level model, we resample each of the 324 detector images of the F158 exposures onto the mosaic pixel grid with the resample step of \texttt{romancal}, with the settings used for the mosaic, and center the image of each star on its position in the mosaic. For each of the 18 detectors, we perform a PCA of the star images from all 18 exposures, a median of 818 per detector, and fit the spatial variation of the 50 leading components with a fourth-order polynomial. The PSF at a given position is the weighted stack of the models of all frames that cover it. In the detector frame, a model of this kind reproduces the focal-plane pattern (Figure \ref{fig:psf}a--c) with a residual rms of 0.003 per component for individual stars and 0.0008 for averages in $6\times6$ cells per detector over all exposures.

The Roman PSF is stable in time for the A3128 observations. Over the 18 F158 exposures, which span 64 minutes, the differences between detectors are constant. Relative to its own time average, the mean ellipticity of the stars on a detector varies from exposure to exposure with an rms of 0.0008 per component and their mean size with an rms of 0.1\%.

\begin{figure*}
\centering
\includegraphics[width=\textwidth]{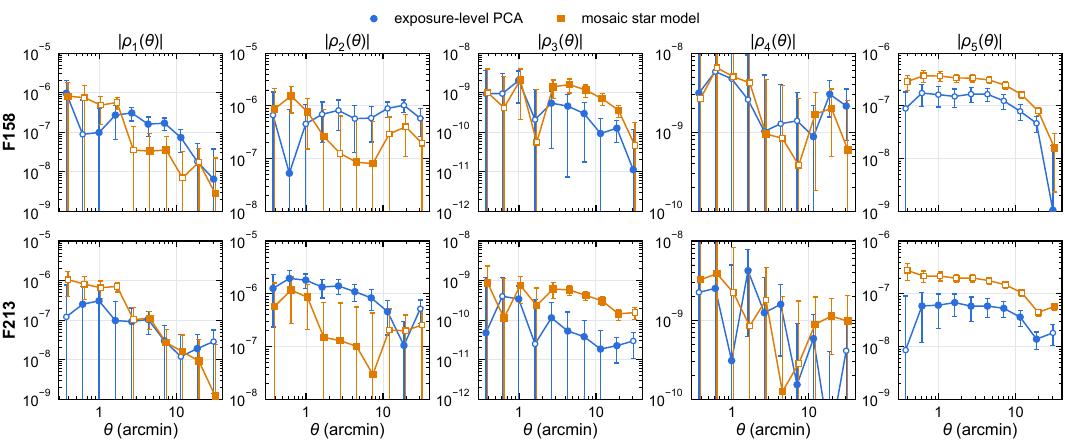}
\caption{Absolute values of the $\rho$ statistics \citep{2010rowe, 2016jarvis} of the two PSF models for F158 (top) and F213 (bottom), measured at the mosaic stars with bootstrap uncertainties. $\rho_1=\langle\delta e\,\delta e\rangle$, $\rho_2=\langle e\,\delta e\rangle$, $\rho_3=\langle (e\,\delta T/T)(e\,\delta T/T)\rangle$, $\rho_4=\langle\delta e\,(e\,\delta T/T)\rangle$, and $\rho_5=\langle e\,(e\,\delta T/T)\rangle$, where $e$ is the model PSF ellipticity, $\delta e$ the star $-$ model residual, and $T$ the second-moment size. Filled symbols are positive and open symbols negative values. Where an error bar reaches zero, it is drawn to the bottom of the panel. Pairs closer than $1\arcsec$ are excluded.}
\label{fig:psf_rho}
\end{figure*}

Figure \ref{fig:psf_rho} shows the absolute values of the $\rho$ statistics of the two PSF models, measured at the stars of the F158 and F213 mosaics. They are below $2\times10^{-6}$ at all separations from $0\farcm3$ to $40\arcmin$, which is negligible relative to the shear of the structures studied here.

As a further test, we repeated the detection, PSF modeling, and shape measurement on the F213 mosaic, which yields 45 sources arcmin$^{-2}$ with the same selection. For galaxies in common, the F213 and F158 ellipticities have a correlation coefficient of 0.89. Mass maps from the two filters for the same galaxies have a pixel correlation of 0.92, and a map of the ellipticity difference, in which the intrinsic shapes cancel, is consistent with noise (rms $S/N$ of 1.04).

\section{Undersampling of the PSF} \label{app:undersampling}
The WFI pixels of $0\farcs11$ do not fully sample the PSF. The diffraction scale $\lambda/D$ of the telescope ($D=2.36$ m) is $0\farcs138$ at 1.58 $\mu$m, which is $Q=1.26$ pixels, where $Q=\lambda/(D\,p)$ for a pixel size $p$. Nyquist sampling requires $Q\geq2$. This value of $Q$ describes diffraction alone. Charge diffusion, interpixel capacitance, pointing jitter, and aberrations broaden the PSF, but the image remains undersampled, as the measurements below show. The other filters range from $Q=0.49$ (F062) to $Q=1.69$ (F213). In a single exposure, the recorded image of a star therefore depends on where its center falls within a pixel. The same effect is present in HST WFC3/IR imaging \citep{2023cfinner}.

We measure this dependence with the stars in the individual exposures, on the native detector pixels. In F158 we use 10,839 images of 1667 unsaturated stars. For each image, we measure the centroid and the quadrupole moments $Q_{ij}$ with a circular Gaussian weight of $\sigma=0\farcs12$ centered on the star. From the moments we compute the ellipticity along the detector axes, $e_1=(Q_{11}-Q_{22})/N$ and $e_2=2Q_{12}/N$ with $N=Q_{11}+Q_{22}+2(Q_{11}Q_{22}-Q_{12}^2)^{1/2}$, which equals $(a-b)/(a+b)$ for an elliptical image and the size $R=(Q_{11}+Q_{22})^{1/2}$. We remove the variation of the PSF over the focal plane and between exposures with a quadratic function of position for each detector and an offset for each exposure. We then subtract the mean of each star over its exposures, for stars with at least four exposures.

\begin{figure*}
\centering
\includegraphics[width=0.75\textwidth]{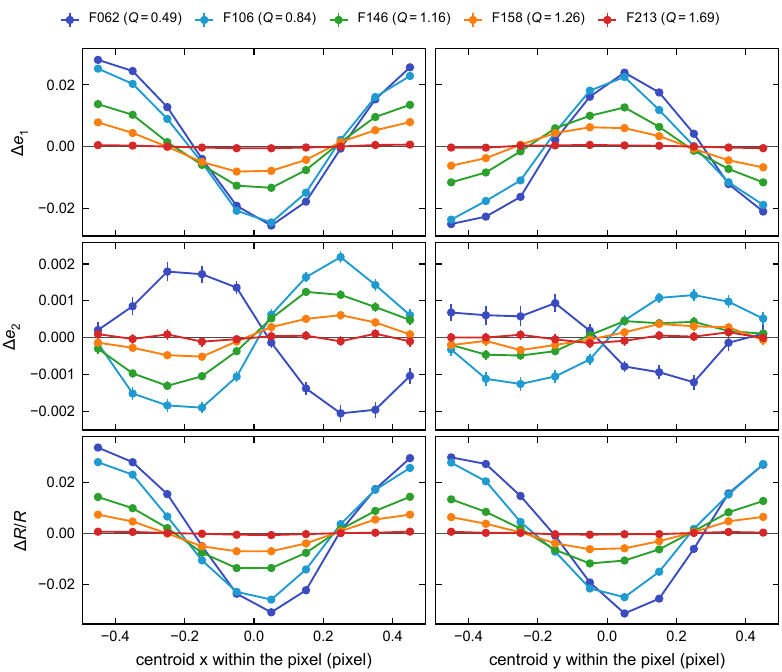}
\caption{Effect of undersampling on the stars of single exposures in the five filters. Ellipticity components and fractional size of the star images against the position of the centroid within a pixel, along the detector $x$ axis (left) and $y$ axis (right). A position of zero is the center of a pixel. Points are medians in bins, after subtracting the variation of the PSF over the focal plane and the mean of each star over its exposures. Moments are measured on the native $0\farcs11$ pixels with a Gaussian weight of $\sigma=0\farcs12$. $Q=\lambda/(D\,p)$ is the diffraction scale in pixels at the central wavelength of the filter, and Nyquist sampling requires $Q\geq2$. The F062, F106, and F146 measurements use the stars selected in F158.}
\label{fig:undersampling_filters}
\end{figure*}

Figure \ref{fig:undersampling_filters} shows the result, with F158 in orange. A star centered on a pixel is narrower along that axis than a star on a pixel boundary. The ellipticity $e_1$ therefore varies with the position of the centroid within the pixel, with a peak-to-peak amplitude of 0.016 along the detector $x$ axis and 0.013 along $y$, and with opposite signs for the two axes. The size varies by 1.4\% and 1.3\%, and $e_2$ by 0.001 or less. The variation of $e_1$ is about half of the largest PSF ellipticities over the focal plane (Figure \ref{fig:psf}a).

The effect grows toward shorter wavelengths (Figure \ref{fig:undersampling_filters}). Along the $x$ axis, the peak-to-peak amplitude of $e_1$ is 0.001 in F213, 0.016 in F158, 0.027 in F146, 0.050 in F106, and 0.054 in F062. The size varies by 0.1\%, 1.4\%, 2.8\%, 5.4\%, and 6.5\% in the same order. These amplitudes are specific to the weight function used here.

Undersampling has two consequences for this work. First, we measure shapes in the mosaic and not in single exposures. The mosaic combines a median of 10 dithered exposures with different pixel positions on a grid of $0\farcs055$, and the PSF model at each position is the stack of the models of the same exposures, so both average over the pixel positions. Second, we build the PSF model from star images in single exposures, and these differ slightly depending on where each star falls on a pixel. Because these differences are random from star to star, the model averages over them, as the mosaic does. We therefore use many stars for each model, those of all 18 exposures on a detector, and 50 principal components. Stars that are left out of the fit show that the model does not overfit. Their residuals improve up to about 50 components and do not improve further with more.

\section{Shear Calibration and Source Redshifts} \label{app:calibration}
For the F158 mosaic, we render S\'ersic galaxies with \textsc{GalSim} \citep{2015rowe}, using the PSF model, the pixel scale, and the correlated noise of the mosaic and the magnitudes and sizes of the F158 catalog, extended to F158 $=28.5$ so that undetected galaxies contribute to the background and to blending. We apply constant shears from $-0.10$ to $0.10$ to each component and process the images with the same detection, PSF model, shape measurement, and source selection as the data.

For the full sample, the calibration factors of the two components, defined by $g_i=\mathcal{M}_i\,e_i$, are $\mathcal{M}_1=1.134\pm0.009$ and $\mathcal{M}_2=1.136\pm0.008$, and the additive biases are below $10^{-3}$. The factor is $\approx1.5$ for galaxies with half-light radii of 1.2--1.4 times that of the PSF and $\approx0.9$ for the largest galaxies. We model it as $\mathcal{M}=1/(A-B\,x)$, with $x=(r_{\rm PSF}/r_{1/2})^2$, $r_{\rm PSF}$ the half-light radius of stars and $r_{1/2}$ that of the galaxy, and find $A=1.100\pm0.012$ and $B=0.726\pm0.039$ (jackknife uncertainties over the simulated images). The simulations show no significant leakage of the PSF ellipticity into the galaxy ellipticities ($\alpha_1=0.04\pm0.05$, $\alpha_2=0.00\pm0.04$).

We test the effective redshift of the sources without a photo-$z$ with a reference catalog \citep[e.g.,][]{2017finner, 2020finner}, the ASTRODEEP-JWST catalog \citep{2024merlin} of the JADES GOODS-North and GOODS-South fields \citep{2004giavalisco, 2026eisenstein}, selected with the same size cut and reweighted to the F158 magnitude distribution of these sources. This distribution has a median redshift of 1.35, and 10\% of its galaxies are at $z<0.5$. Replacing $z=1.13$ with the lensing efficiency averaged over this distribution changes the masses of all halos by at most 0.03 dex.

As a test of the calibration and of the redshift assignment, we refit the model with the brighter and fainter halves of the sources (divided at F158 $=25.1$) and with the sources with and without photo-$z$ separately. The masses of the two magnitude halves agree within $1.7\sigma$ for every halo ($\chi^2=7.8$ for eight halos), and those of the two redshift subsets within $2.4\sigma$ ($\chi^2=10.6$). The largest difference is for WH0328.6, whose mass is the most sensitive to the redshifts assigned to sources without photo-$z$.

\section{The Other Five Clusters} \label{app:structures}
\begin{figure*}
\centering
\includegraphics[width=0.66\textwidth]{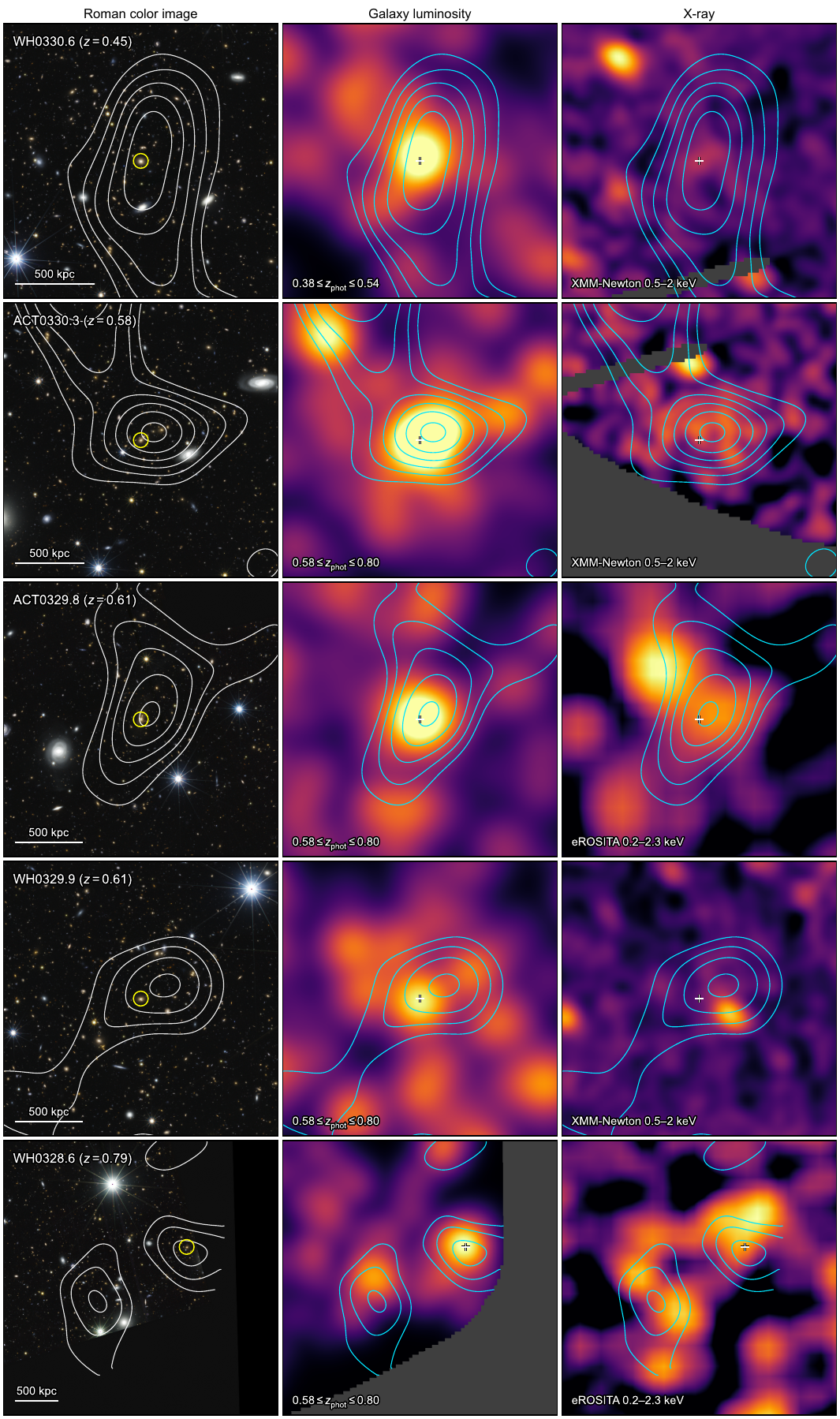}
\caption{Same as Figure \ref{fig:closeMain} for WH0330.6, ACT0330.3, ACT0329.8, WH0329.9, and WH0328.6 (top to bottom), with contours from the high-redshift map. The boxes are $5\arcmin$ on a side, except $7\arcmin$ for WH0328.6. Yellow circles mark the brightest galaxy of each structure. XMM-Newton does not cover ACT0329.8 and WH0328.6, and for them the right panel is the eROSITA eRASS1 0.2--2.3 keV image, smoothed with a $20\arcsec$ Gaussian.}
\label{fig:closeBG}
\end{figure*}

Figure \ref{fig:closeBG} shows the five clusters at $z\geq0.45$ in Table \ref{tab:halos} in the same way as Figure \ref{fig:closeMain}: WH0330.6 at $z\approx0.45$, and ACT0330.3, ACT0329.8, WH0329.9, and WH0328.6 at $z\approx0.6$--0.8. In each, the mass peak lies on a concentration of galaxies in the photo-$z$ slice of the cluster (middle column).

WH0328.6, at the edge of the field, has a second mass peak $2\farcm7$ to its east-southeast ($S/N=4.4$, lower left in its row). This is the peak that we model as a separate halo in Section \ref{sec:literature}. Its redshift is unclear. Within $1\farcm2$ of it are 12 galaxies in the photo-$z$ slice of WH0328.6, but it is also $0\farcm7$ from an eRASS1 X-ray source that the eRASS1 catalog places at $z=0.060$ \citep{2024bulbul}, and a bright galaxy (F158 $=14.5$) with a photo-$z$ of 0.01 lies within the same radius.

\bibliography{refs}

@ARTICLE{1996bertin,
       author = {{Bertin}, E. and {Arnouts}, S.},
        title = "{SExtractor: Software for source extraction.}",
      journal = {\aaps},
         year = "1996",
        month = "Jun",
       volume = {117},
        pages = {393-404},
          doi = {10.1051/aas:1996164},
       adsurl = {https://ui.adsabs.harvard.edu/abs/1996A&AS..117..393B}
}

@ARTICLE{1997navarro,
       author = {{Navarro}, Julio F. and {Frenk}, Carlos S. and {White}, Simon D.~M.},
        title = "{A Universal Density Profile from Hierarchical Clustering}",
      journal = {\apj},
         year = "1997",
        month = "Dec",
       volume = {490},
       number = {2},
        pages = {493-508},
          doi = {10.1086/304888},
archivePrefix = {arXiv},
       eprint = {astro-ph/9611107},
 primaryClass = {astro-ph},
       adsurl = {https://ui.adsabs.harvard.edu/abs/1997ApJ...490..493N}
}

@ARTICLE{2000wright,
       author = {{Wright}, Candace Oaxaca and {Brainerd}, Tereasa G.},
        title = "{Gravitational Lensing by NFW Halos}",
      journal = {\apj},
         year = 2000,
        month = may,
       volume = {534},
       number = {1},
        pages = {34-40},
          doi = {10.1086/308744},
       adsurl = {https://ui.adsabs.harvard.edu/abs/2000ApJ...534...34W}
}

@ARTICLE{2006wittman,
       author = {{Wittman}, D. and {Dell'Antonio}, I.~P. and {Hughes}, J.~P. and {Margoniner}, V.~E. and {Tyson}, J.~A. and {Cohen}, J.~G. and {Norman}, D.},
        title = "{First Results on Shear-selected Clusters from the Deep Lens Survey: Optical Imaging, Spectroscopy, and X-Ray Follow-up}",
      journal = {\apj},
         year = 2006,
        month = may,
       volume = {643},
       number = {1},
        pages = {128-143},
          doi = {10.1086/502621},
archivePrefix = {arXiv},
       eprint = {astro-ph/0507606},
 primaryClass = {astro-ph},
       adsurl = {https://ui.adsabs.harvard.edu/abs/2006ApJ...643..128W}
}

@ARTICLE{2007jee,
       author = {{Jee}, M.~J. and {Blakeslee}, J.~P. and {Sirianni}, M. and
         {Martel}, A.~R. and {White}, R.~L. and {Ford}, H.~C.},
        title = "{Principal Component Analysis of the Time- and Position-dependent Point-Spread Function of the Advanced Camera for Surveys}",
      journal = {\pasp},
         year = "2007",
        month = "Dec",
       volume = {119},
       number = {862},
        pages = {1403-1419},
          doi = {10.1086/524849},
archivePrefix = {arXiv},
       eprint = {0710.5560},
 primaryClass = {astro-ph},
       adsurl = {https://ui.adsabs.harvard.edu/abs/2007PASP..119.1403J}
}

@ARTICLE{2007miyazaki,
       author = {{Miyazaki}, Satoshi and {Hamana}, Takashi and {Ellis}, Richard S. and {Kashikawa}, Nobunari and {Massey}, Richard J. and {Taylor}, James and {Refregier}, Alexandre},
        title = "{A Subaru Weak-Lensing Survey. I. Cluster Candidates and Spectroscopic Verification}",
      journal = {\apj},
         year = 2007,
        month = nov,
       volume = {669},
       number = {2},
        pages = {714-728},
          doi = {10.1086/521621},
archivePrefix = {arXiv},
       eprint = {0707.2249},
 primaryClass = {astro-ph},
       adsurl = {https://ui.adsabs.harvard.edu/abs/2007ApJ...669..714M}
}

@ARTICLE{2008duffy,
       author = {{Duffy}, Alan R. and {Schaye}, Joop and {Kay}, Scott T. and
         {Dalla Vecchia}, Claudio},
        title = "{Dark matter halo concentrations in the Wilkinson Microwave Anisotropy Probe year 5 cosmology}",
      journal = {\mnras},
         year = "2008",
        month = "Oct",
       volume = {390},
       number = {1},
        pages = {L64-L68},
          doi = {10.1111/j.1745-3933.2008.00537.x},
archivePrefix = {arXiv},
       eprint = {0804.2486},
 primaryClass = {astro-ph},
       adsurl = {https://ui.adsabs.harvard.edu/abs/2008MNRAS.390L..64D}
}

@ARTICLE{2010rowe,
       author = {{Rowe}, Barnaby},
        title = "{Improving PSF modelling for weak gravitational lensing using new methods in model selection}",
      journal = {\mnras},
         year = 2010,
        month = may,
       volume = {404},
       number = {1},
        pages = {350-366},
          doi = {10.1111/j.1365-2966.2010.16277.x},
archivePrefix = {arXiv},
       eprint = {0904.3056},
 primaryClass = {astro-ph.CO},
       adsurl = {https://ui.adsabs.harvard.edu/abs/2010MNRAS.404..350R}
}

@ARTICLE{2013jee,
       author = {{Jee}, M. James and {Tyson}, J. Anthony and {Schneider}, Michael D. and
         {Wittman}, David and {Schmidt}, Samuel and {Hilbert}, Stefan},
        title = "{Cosmic Shear Results from the Deep Lens Survey. I. Joint Constraints on {\ensuremath{\Omega}}$_{ M }$ and {\ensuremath{\sigma}}$_{8}$ with a Two-dimensional Analysis}",
      journal = {\apj},
         year = "2013",
        month = "Mar",
       volume = {765},
       number = {1},
          eid = {74},
        pages = {74},
          doi = {10.1088/0004-637X/765/1/74},
archivePrefix = {arXiv},
       eprint = {1210.2732},
 primaryClass = {astro-ph.CO},
       adsurl = {https://ui.adsabs.harvard.edu/abs/2013ApJ...765...74J}
}

@ARTICLE{2015spergel,
       author = {{Spergel}, D. and {Gehrels}, N. and {Baltay}, C. and {Bennett}, D. and {Breckinridge}, J. and {Donahue}, M. and {Dressler}, A. and {Gaudi}, B.~S. and {Greene}, T. and {Guyon}, O. and {Hirata}, C. and {Kalirai}, J. and {Kasdin}, N.~J. and {Macintosh}, B. and {Moos}, W. and {Perlmutter}, S. and {Postman}, M. and {Rauscher}, B. and {Rhodes}, J. and {Wang}, Y. and {Weinberg}, D. and {Benford}, D. and {Hudson}, M. and {Jeong}, W. -S. and {Mellier}, Y. and {Traub}, W. and {Yamada}, T. and {Capak}, P. and {Colbert}, J. and {Masters}, D. and {Penny}, M. and {Savransky}, D. and {Stern}, D. and {Zimmerman}, N. and {Barry}, R. and {Bartusek}, L. and {Carpenter}, K. and {Cheng}, E. and {Content}, D. and {Dekens}, F. and {Demers}, R. and {Grady}, K. and {Jackson}, C. and {Kuan}, G. and {Kruk}, J. and {Melton}, M. and {Nemati}, B. and {Parvin}, B. and {Poberezhskiy}, I. and {Peddie}, C. and {Ruffa}, J. and {Wallace}, J.~K. and {Whipple}, A. and {Wollack}, E. and {Zhao}, F.},
        title = "{Wide-Field InfrarRed Survey Telescope-Astrophysics Focused Telescope Assets WFIRST-AFTA 2015 Report}",
      journal = {arXiv e-prints},
         year = 2015,
        month = mar,
          eid = {arXiv:1503.03757},
        pages = {arXiv:1503.03757},
archivePrefix = {arXiv},
       eprint = {1503.03757},
 primaryClass = {astro-ph.IM},
       adsurl = {https://ui.adsabs.harvard.edu/abs/2015arXiv150303757S}
}

@ARTICLE{2019akeson,
       author = {{Akeson}, Rachel and {Armus}, Lee and {Bachelet}, Etienne and {Bailey}, Vanessa and {Bartusek}, Lisa and {Bellini}, Andrea and {Benford}, Dominic and {Bennett}, David and {Bhattacharya}, Aparna and {Bohlin}, Ralph and {Boyer}, Martha and {Bozza}, Valerio and {Bryden}, Geoffrey and {Calchi Novati}, Sebastiano and {Carpenter}, Kenneth and {Casertano}, Stefano and {Choi}, Ami and {Content}, David and {Dayal}, Pratika and {Dressler}, Alan and {Dor{\'e}}, Olivier and {Fall}, S. Michael and {Fan}, Xiaohui and {Fang}, Xiao and {Filippenko}, Alexei and {Finkelstein}, Steven and {Foley}, Ryan and {Furlanetto}, Steven and {Kalirai}, Jason and {Gaudi}, B. Scott and {Gilbert}, Karoline and {Girard}, Julien and {Grady}, Kevin and {Greene}, Jenny and {Guhathakurta}, Puragra and {Heinrich}, Chen and {Hemmati}, Shoubaneh and {Hendel}, David and {Henderson}, Calen and {Henning}, Thomas and {Hirata}, Christopher and {Ho}, Shirley and {Huff}, Eric and {Hutter}, Anne and {Jansen}, Rolf and {Jha}, Saurabh and {Johnson}, Samson and {Jones}, David and {Kasdin}, Jeremy and {Kelly}, Patrick and {Kirshner}, Robert and {Koekemoer}, Anton and {Kruk}, Jeffrey and {Lewis}, Nikole and {Macintosh}, Bruce and {Madau}, Piero and {Malhotra}, Sangeeta and {Mandel}, Kaisey and {Massara}, Elena and {Masters}, Daniel and {McEnery}, Julie and {McQuinn}, Kristen and {Melchior}, Peter and {Melton}, Mark and {Mennesson}, Bertrand and {Peeples}, Molly and {Penny}, Matthew and {Perlmutter}, Saul and {Pisani}, Alice and {Plazas}, Andr{\'e}s and {Poleski}, Radek and {Postman}, Marc and {Ranc}, Cl{\'e}ment and {Rauscher}, Bernard and {Rest}, Armin and {Roberge}, Aki and {Robertson}, Brant and {Rodney}, Steven and {Rhoads}, James and {Rhodes}, Jason and {Ryan}, Russell, Jr. and {Sahu}, Kailash and {Sand}, David and {Scolnic}, Dan and {Seth}, Anil and {Shvartzvald}, Yossi and {Siellez}, Karelle and {Smith}, Arfon and {Spergel}, David and {Stassun}, Keivan and {Street}, Rachel and {Strolger}, Louis-Gregory and {Szalay}, Alexander and {Trauger}, John and {Troxel}, M.~A. and {Turnbull}, Margaret and {van der Marel}, Roeland and {von der Linden}, Anja and {Wang}, Yun and {Weinberg}, David and {Williams}, Benjamin and {Windhorst}, Rogier and {Wollack}, Edward and {Wu}, Hao-Yi and {Yee}, Jennifer and {Zimmerman}, Neil},
        title = "{The Wide Field Infrared Survey Telescope: 100 Hubbles for the 2020s}",
      journal = {arXiv e-prints},
         year = 2019,
        month = feb,
          eid = {arXiv:1902.05569},
        pages = {arXiv:1902.05569},
archivePrefix = {arXiv},
       eprint = {1902.05569},
 primaryClass = {astro-ph.IM},
       adsurl = {https://ui.adsabs.harvard.edu/abs/2019arXiv190205569A}
}

@ARTICLE{2017finner,
       author = {{Finner}, Kyle and {Jee}, M. James and {Golovich}, Nathan and
         {Wittman}, David and {Dawson}, William and {Gruen}, Daniel and
         {Koekemoer}, Anton M. and {Lemaux}, Brian C. and {Seitz}, Stella},
        title = "{MC$^{2}$: Subaru and Hubble Space Telescope Weak-lensing Analysis of the Double Radio Relic Galaxy Cluster PLCK G287.0+32.9}",
      journal = {\apj},
         year = "2017",
        month = "Dec",
       volume = {851},
       number = {1},
          eid = {46},
        pages = {46},
          doi = {10.3847/1538-4357/aa998c},
archivePrefix = {arXiv},
       eprint = {1710.02527},
 primaryClass = {astro-ph.CO},
       adsurl = {https://ui.adsabs.harvard.edu/abs/2017ApJ...851...46F}
}

@ARTICLE{2020finner,
       author = {{Finner}, Kyle and {James Jee}, M. and {Webb}, Tracy and {Wilson}, Gillian and {Perlmutter}, Saul and {Muzzin}, Adam and {Hlavacek-Larrondo}, Julie},
        title = "{Constraining the Mass of the Emerging Galaxy Cluster SpARCS1049+56 at z = 1.71 with Infrared Weak Lensing}",
      journal = {\apj},
         year = 2020,
        month = apr,
       volume = {893},
       number = {1},
          eid = {10},
        pages = {10},
          doi = {10.3847/1538-4357/ab7bdb},
archivePrefix = {arXiv},
       eprint = {2002.01956},
 primaryClass = {astro-ph.CO},
       adsurl = {https://ui.adsabs.harvard.edu/abs/2020ApJ...893...10F}
}

@ARTICLE{2025finner,
       author = {{Finner}, Kyle and {Jee}, M. James and {Cho}, Hyejeon and {HyeongHan}, Kim and {Lee}, Wonki and {van Weeren}, Reinout J. and {Wittman}, David and {Yoon}, Mijin},
        title = "{Weak-lensing Characterization of the Dark Matter in 29 Merging Clusters that Exhibit Radio Relics}",
      journal = {\apjs},
         year = 2025,
        month = mar,
       volume = {277},
       number = {1},
          eid = {28},
        pages = {28},
          doi = {10.3847/1538-4365/adb0b6},
archivePrefix = {arXiv},
       eprint = {2407.02557},
 primaryClass = {astro-ph.CO},
       adsurl = {https://ui.adsabs.harvard.edu/abs/2025ApJS..277...28F}
}

@ARTICLE{2021hilton,
       author = {{Hilton}, M. and {Sif{\'o}n}, C. and {Naess}, S. and {Madhavacheril}, M. and {Oguri}, M. and {Rozo}, E. and {Rykoff}, E. and {Abbott}, T.~M.~C. and {Adhikari}, S. and {Aguena}, M. and {Aiola}, S. and {Allam}, S. and {Amodeo}, S. and {Amon}, A. and {Annis}, J. and {Ansarinejad}, B. and {Aros-Bunster}, C. and {Austermann}, J.~E. and {Avila}, S. and {Bacon}, D. and {Battaglia}, N. and {Beall}, J.~A. and {Becker}, D.~T. and {Bernstein}, G.~M. and {Bertin}, E. and {Bhandarkar}, T. and {Bhargava}, S. and {Bond}, J.~R. and {Brooks}, D. and {Burke}, D.~L. and {Calabrese}, E. and {Carrasco Kind}, M. and {Carretero}, J. and {Choi}, S.~K. and {Choi}, A. and {Conselice}, C. and {da Costa}, L.~N. and {Costanzi}, M. and {Crichton}, D. and {Crowley}, K.~T. and {D{\"u}nner}, R. and {Denison}, E.~V. and {Devlin}, M.~J. and {Dicker}, S.~R. and {Diehl}, H.~T. and {Dietrich}, J.~P. and {Doel}, P. and {Duff}, S.~M. and {Duivenvoorden}, A.~J. and {Dunkley}, J. and {Everett}, S. and {Ferraro}, S. and {Ferrero}, I. and {Fert{\'e}}, A. and {Flaugher}, B. and {Frieman}, J. and {Gallardo}, P.~A. and {Garc{\'\i}a-Bellido}, J. and {Gaztanaga}, E. and {Gerdes}, D.~W. and {Giles}, P. and {Golec}, J.~E. and {Gralla}, M.~B. and {Grandis}, S. and {Gruen}, D. and {Gruendl}, R.~A. and {Gschwend}, J. and {Gutierrez}, G. and {Han}, D. and {Hartley}, W.~G. and {Hasselfield}, M. and {Hill}, J.~C. and {Hilton}, G.~C. and {Hincks}, A.~D. and {Hinton}, S.~R. and {Ho}, S.-P.~P. and {Honscheid}, K. and {Hoyle}, B. and {Hubmayr}, J. and {Huffenberger}, K.~M. and {Hughes}, J.~P. and {Jaelani}, A.~T. and {Jain}, B. and {James}, D.~J. and {Jeltema}, T. and {Kent}, S. and {Knowles}, K. and {Koopman}, B.~J. and {Kuehn}, K. and {Lahav}, O. and {Lima}, M. and {Lin}, Y.-T. and {Lokken}, M. and {Loubser}, S.~I. and {MacCrann}, N. and {Maia}, M.~A.~G. and {Marriage}, T.~A. and {Martin}, J. and {McMahon}, J. and {Melchior}, P. and {Menanteau}, F. and {Miquel}, R. and {Miyatake}, H. and {Moodley}, K. and {Morgan}, R. and {Mroczkowski}, T. and {Nati}, F. and {Newburgh}, L.~B. and {Niemack}, M.~D. and {Nishizawa}, A.~J. and {Ogando}, R.~L.~C. and {Orlowski-Scherer}, J. and {Page}, L.~A. and {Palmese}, A. and {Partridge}, B. and {Paz-Chinch{\'o}n}, F. and {Phakathi}, P. and {Plazas}, A.~A. and {Robertson}, N.~C. and {Romer}, A.~K. and {Carnero Rosell}, A. and {Salatino}, M. and {Sanchez}, E. and {Schaan}, E. and {Schillaci}, A. and {Sehgal}, N. and {Serrano}, S. and {Shin}, T. and {Simon}, S.~M. and {Smith}, M. and {Soares-Santos}, M. and {Spergel}, D.~N. and {Staggs}, S.~T. and {Storer}, E.~R. and {Suchyta}, E. and {Swanson}, M.~E.~C. and {Tarle}, G. and {Thomas}, D. and {To}, C. and {Trac}, H. and {Ullom}, J.~N. and {Vale}, L.~R. and {Van Lanen}, J. and {Vavagiakis}, E.~M. and {De Vicente}, J. and {Wilkinson}, R.~D. and {Wollack}, E.~J. and {Xu}, Z. and {Zhang}, Y.},
        title = "{The Atacama Cosmology Telescope: A Catalog of >4000 Sunyaev-Zel{\textquoteright}dovich Galaxy Clusters}",
      journal = {\apjs},
         year = 2021,
        month = mar,
       volume = {253},
       number = {1},
          eid = {3},
        pages = {3},
          doi = {10.3847/1538-4365/abd023},
archivePrefix = {arXiv},
       eprint = {2009.11043},
 primaryClass = {astro-ph.CO},
       adsurl = {https://ui.adsabs.harvard.edu/abs/2021ApJS..253....3H}
}

@ARTICLE{2021oguri,
       author = {{Oguri}, Masamune and {Miyazaki}, Satoshi and {Li}, Xiangchong and {Luo}, Wentao and {Mitsuishi}, Ikuyuki and {Miyatake}, Hironao and {More}, Surhud and {Nishizawa}, Atsushi J. and {Okabe}, Nobuhiro and {Ota}, Naomi and {Plazas Malag{\'o}n}, Andr{\'e}s A. and {Utsumi}, Yousuke},
        title = "{Hundreds of weak lensing shear-selected clusters from the Hyper Suprime-Cam Subaru Strategic Program S19A data}",
      journal = {\pasj},
         year = 2021,
        month = aug,
       volume = {73},
       number = {4},
        pages = {817-829},
          doi = {10.1093/pasj/psab047},
archivePrefix = {arXiv},
       eprint = {2103.15016},
 primaryClass = {astro-ph.CO},
       adsurl = {https://ui.adsabs.harvard.edu/abs/2021PASJ...73..817O}
}

@ARTICLE{2023cfinner,
       author = {{Finner}, Kyle and {Lee}, Bomee and {Chary}, Ranga-Ram and {Jee}, M. James and {Hirata}, Christopher and {Congedo}, Giuseppe and {Taylor}, Peter and {HyeongHan}, Kim},
        title = "{Near-IR Weak-lensing (NIRWL) Measurements in the CANDELS Fields. I. Point-spread Function Modeling and Systematics}",
      journal = {\apj},
         year = 2023,
        month = nov,
       volume = {958},
       number = {1},
          eid = {33},
        pages = {33},
          doi = {10.3847/1538-4357/acfafd},
archivePrefix = {arXiv},
       eprint = {2301.07725},
 primaryClass = {astro-ph.GA},
       adsurl = {https://ui.adsabs.harvard.edu/abs/2023ApJ...958...33F}
}

@ARTICLE{2023wittman,
       author = {{Wittman}, David and {Stancioli}, Rodrigo and {Finner}, Kyle and {Bouhrik}, Faik and {van Weeren}, Reinout and {Botteon}, Andrea},
        title = "{A New Galaxy Cluster Merger Capable of Probing Dark Matter: A56}",
      journal = {\apj},
         year = 2023,
        month = sep,
       volume = {954},
       number = {1},
          eid = {36},
        pages = {36},
          doi = {10.3847/1538-4357/acdb73},
archivePrefix = {arXiv},
       eprint = {2306.01715},
 primaryClass = {astro-ph.CO},
       adsurl = {https://ui.adsabs.harvard.edu/abs/2023ApJ...954...36W}
}

@ARTICLE{2024bulbul,
       author = {{Bulbul}, E. and {Liu}, A. and {Kluge}, M. and {Zhang}, X. and {Sanders}, J.~S. and {Bahar}, Y.~E. and {Ghirardini}, V. and {Artis}, E. and {Seppi}, R. and {Garrel}, C. and {Ramos-Ceja}, M.~E. and {Comparat}, J. and {Balzer}, F. and {B{\"o}ckmann}, K. and {Br{\"u}ggen}, M. and {Clerc}, N. and {Dennerl}, K. and {Dolag}, K. and {Freyberg}, M. and {Grandis}, S. and {Gruen}, D. and {Kleinebreil}, F. and {Krippendorf}, S. and {Lamer}, G. and {Merloni}, A. and {Migkas}, K. and {Nandra}, K. and {Pacaud}, F. and {Predehl}, P. and {Reiprich}, T.~H. and {Schrabback}, T. and {Veronica}, A. and {Weller}, J. and {Zelmer}, S.},
        title = "{The SRG/eROSITA All-Sky Survey. The first catalog of galaxy clusters and groups in the Western Galactic Hemisphere}",
      journal = {\aap},
         year = 2024,
        month = may,
       volume = {685},
          eid = {A106},
        pages = {A106},
          doi = {10.1051/0004-6361/202348264},
archivePrefix = {arXiv},
       eprint = {2402.08452},
 primaryClass = {astro-ph.CO},
       adsurl = {https://ui.adsabs.harvard.edu/abs/2024A&A...685A.106B}
}

@ARTICLE{2022astropy,
       author = {{Astropy Collaboration} and {Price-Whelan}, Adrian M. and {Lim}, Pey Lian and {Earl}, Nicholas and {Starkman}, Nathaniel and {Bradley}, Larry and {Shupe}, David L. and {Patil}, Aarya A. and {Corrales}, Lia and {Brasseur}, C.~E. and {N{\"o}the}, Maximilian and {Donath}, Axel and {Tollerud}, Erik and {Morris}, Brett M. and {Ginsburg}, Adam and {Vaher}, Eero and {Weaver}, Benjamin A. and {Tocknell}, James and {Jamieson}, William and {van Kerkwijk}, Marten H. and {Robitaille}, Thomas P. and {Merry}, Bruce and {Bachetti}, Matteo and {G{\"u}nther}, H. Moritz and {Aldcroft}, Thomas L. and {Alvarado-Montes}, Jaime A. and {Archibald}, Anne M. and {B{\'o}di}, Attila and {Bapat}, Shreyas and {Barentsen}, Geert and {Baz{\'a}n}, Juanjo and {Biswas}, Manish and {Boquien}, M{\'e}d{\'e}ric and {Burke}, D.~J. and {Cara}, Daria and {Cara}, Mihai and {Conroy}, Kyle E. and {Conseil}, Simon and {Craig}, Matthew W. and {Cross}, Robert M. and {Cruz}, Kelle L. and {D'Eugenio}, Francesco and {Dencheva}, Nadia and {Devillepoix}, Hadrien A.~R. and {Dietrich}, J{\"o}rg P. and {Eigenbrot}, Arthur Davis and {Erben}, Thomas and {Ferreira}, Leonardo and {Foreman-Mackey}, Daniel and {Fox}, Ryan and {Freij}, Nabil and {Garg}, Suyog and {Geda}, Robel and {Glattly}, Lauren and {Gondhalekar}, Yash and {Gordon}, Karl D. and {Grant}, David and {Greenfield}, Perry and {Groener}, Austen M. and {Guest}, Steve and {Gurovich}, Sebastian and {Handberg}, Rasmus and {Hart}, Akeem and {Hatfield-Dodds}, Zac and {Homeier}, Derek and {Hosseinzadeh}, Griffin and {Jenness}, Tim and {Jones}, Craig K. and {Joseph}, Prajwel and {Kalmbach}, J. Bryce and {Karamehmetoglu}, Emir and {Ka{\l}uszy{\'n}ski}, Miko{\l}aj and {Kelley}, Michael S.~P. and {Kern}, Nicholas and {Kerzendorf}, Wolfgang E. and {Koch}, Eric W. and {Kulumani}, Shankar and {Lee}, Antony and {Ly}, Chun and {Ma}, Zhiyuan and {MacBride}, Conor and {Maljaars}, Jakob M. and {Muna}, Demitri and {Murphy}, N.~A. and {Norman}, Henrik and {O'Steen}, Richard and {Oman}, Kyle A. and {Pacifici}, Camilla and {Pascual}, Sergio and {Pascual-Granado}, J. and {Patil}, Rohit R. and {Perren}, Gabriel I. and {Pickering}, Timothy E. and {Rastogi}, Tanuj and {Roulston}, Benjamin R. and {Ryan}, Daniel F. and {Rykoff}, Eli S. and {Sabater}, Jose and {Sakurikar}, Parikshit and {Salgado}, Jes{\'u}s and {Sanghi}, Aniket and {Saunders}, Nicholas and {Savchenko}, Volodymyr and {Schwardt}, Ludwig and {Seifert-Eckert}, Michael and {Shih}, Albert Y. and {Jain}, Anany Shrey and {Shukla}, Gyanendra and {Sick}, Jonathan and {Simpson}, Chris and {Singanamalla}, Sudheesh and {Singer}, Leo P. and {Singhal}, Jaladh and {Sinha}, Manodeep and {Sip{\H{o}}cz}, Brigitta M. and {Spitler}, Lee R. and {Stansby}, David and {Streicher}, Ole and {{\v{S}}umak}, Jani and {Swinbank}, John D. and {Taranu}, Dan S. and {Tewary}, Nikita and {Tremblay}, Grant R. and {Val-Borro}, Miguel de and {Van Kooten}, Samuel J. and {Vasovi{\'c}}, Zlatan and {Verma}, Shresth and {de Miranda Cardoso}, Jos{\'e} Vin{\'\i}cius and {Williams}, Peter K.~G. and {Wilson}, Tom J. and {Winkel}, Benjamin and {Wood-Vasey}, W.~M. and {Xue}, Rui and {Yoachim}, Peter and {Zhang}, Chen and {Zonca}, Andrea and {Astropy Project Contributors}},
        title = "{The Astropy Project: Sustaining and Growing a Community-oriented Open-source Project and the Latest Major Release (v5.0) of the Core Package}",
      journal = {\apj},
         year = 2022,
        month = aug,
       volume = {935},
       number = {2},
          eid = {167},
        pages = {167},
          doi = {10.3847/1538-4357/ac7c74},
archivePrefix = {arXiv},
       eprint = {2206.14220},
 primaryClass = {astro-ph.IM},
       adsurl = {https://ui.adsabs.harvard.edu/abs/2022ApJ...935..167A}
}

@ARTICLE{2025cha,
       author = {{Cha}, Sangjun and {Cho}, Boseong Young and {Joo}, Hyungjin and {Lee}, Wonki and {HyeongHan}, Kim and {Scofield}, Zachary P. and {Finner}, Kyle and {Jee}, M. James},
        title = "{A High-Caliber View of the Bullet Cluster through JWST Strong and Weak Lensing Analyses}",
      journal = {\apjl},
         year = 2025,
        month = jul,
       volume = {987},
       number = {1},
          eid = {L15},
        pages = {L15},
          doi = {10.3847/2041-8213/add2f0},
archivePrefix = {arXiv},
       eprint = {2503.21870},
 primaryClass = {astro-ph.GA},
       adsurl = {https://ui.adsabs.harvard.edu/abs/2025ApJ...987L..15C}
}

@ARTICLE{2026scofield,
       author = {{Scofield}, Zachary P. and {Finner}, Kyle and {Joo}, Hyungjin and {Jee}, M. James and {Lee}, Wonki and {Cha}, Sangjun and {Kim}, Jinhyub and {Lin}, Yu-heng and {Chary}, Ranga-Ram and {Faisst}, Andreas and {Lee}, Bomee},
        title = "{An Active Galaxy Cluster Merger at Cosmic Noon Revealed by JWST Weak Lensing and Multiwavelength Probes}",
      journal = {\apjl},
         year = 2026,
        month = mar,
       volume = {999},
       number = {1},
          eid = {L1},
        pages = {L1},
          doi = {10.3847/2041-8213/ae447a},
archivePrefix = {arXiv},
       eprint = {2512.11022},
 primaryClass = {astro-ph.GA},
       adsurl = {https://ui.adsabs.harvard.edu/abs/2026ApJ...999L...1S}
}

@ARTICLE{2002rose,
  author = {{Rose}, J.~A. and {Gaba}, A.~E. and {Christiansen}, W.~A. and {Davis}, D.~S. and {Caldwell}, N. and {Hunstead}, R.~W. and {Johnston-Hollitt}, M.},
  title = "{Multiple Merging Events in the Double Cluster A3128/A3125}", journal = {\aj}, year = 2002, volume = 123, pages = {1216},
  doi = {10.1086/339183},
  eprint = {astro-ph/0112346}
}

@ARTICLE{2007werner,
  author = {{Werner}, N. and {Churazov}, E. and {Finoguenov}, A. and {Markevitch}, M. and {Burenin}, R. and {Kaastra}, J.~S. and {B{\"o}hringer}, H.},
  title = "{Complex X-ray morphology of Abell 3128: a distant cluster behind a disturbed cluster}", journal = {\aap}, year = 2007, volume = 474, pages = {707},
  doi = {10.1051/0004-6361:20077990},
  eprint = {0708.3253}
}

@ARTICLE{2005fleenor,
  author = {{Fleenor}, M.~C. and {Rose}, J.~A. and {Christiansen}, W.~A. and {Hunstead}, R.~W. and {Johnston-Hollitt}, M. and {Drinkwater}, M.~J. and {Saunders}, W.},
  title = "{Large-Scale Velocity Structures in the Horologium-Reticulum Supercluster}", journal = {\aj}, year = 2005, volume = 130, pages = {957},
  doi = {10.1086/431972},
  eprint = {astro-ph/0505361}
}

@ARTICLE{2024merloni,
  author = {{Merloni}, A. and {Lamer}, G. and {Liu}, T. and others},
  title = "{The SRG/eROSITA all-sky survey. First X-ray catalogues and data release of the western Galactic hemisphere}", journal = {\aap}, year = 2024, volume = 682, eid = {A34},
  pages = {A34},
  doi = {10.1051/0004-6361/202347165},
  eprint = {2401.17274}
}

@ARTICLE{2016jarvis,
  author = {{Jarvis}, M. and {Sheldon}, E. and {Zuntz}, J. and others},
  title = "{The DES Science Verification weak lensing shear catalogues}", journal = {\mnras}, year = 2016, volume = 460, pages = {2245},
  doi = {10.1093/mnras/stw990},
  eprint = {1507.05603}
}

@ARTICLE{2015mccleary,
  author = {{McCleary}, J. and {dell'Antonio}, I. and {Huwe}, P.},
  title = "{Mass Substructure in Abell 3128}", journal = {\apj}, year = 2015, volume = 805, eid = {40},
  doi = {10.1088/0004-637X/805/1/40}, eprint = {1503.02823},
  pages = {40}
}

@ARTICLE{2011piffaretti,
  author = {{Piffaretti}, R. and {Arnaud}, M. and {Pratt}, G.~W. and {Pointecouteau}, E. and {Melin}, J.-B.},
  title = "{The MCXC: a meta-catalogue of x-ray detected clusters of galaxies}", journal = {\aap}, year = 2011, volume = 534, eid = {A109},
  doi = {10.1051/0004-6361/201015377},
  pages = {A109},
  eprint = {1007.1916}
}

@ARTICLE{2015bleem,
  author = {{Bleem}, L.~E. and {Stalder}, B. and {de Haan}, T. and others},
  title = "{Galaxy Clusters Discovered via the Sunyaev-Zel'dovich Effect in the 2500-Square-Degree SPT-SZ Survey}", journal = {\apjs}, year = 2015, volume = 216, eid = {27},
  doi = {10.1088/0067-0049/216/2/27},
  pages = {27},
  eprint = {1409.0850}
}

@ARTICLE{2016planck_psz2,
  author = {{Planck Collaboration} and {Ade}, P.~A.~R. and others},
  title = "{Planck 2015 results. XXVII. The second Planck catalogue of Sunyaev-Zeldovich sources}", journal = {\aap}, year = 2016, volume = 594, eid = {A27},
  doi = {10.1051/0004-6361/201525823},
  pages = {A27},
  eprint = {1502.01598}
}

@ARTICLE{2010menanteau,
  author = {{Menanteau}, F. and {Gonz{\'a}lez}, J. and {Juin}, J.-B. and others},
  title = "{The Atacama Cosmology Telescope: Physical Properties and Purity of a Galaxy Cluster Sample Selected via the Sunyaev-Zel'dovich Effect}",
  journal = {\apj}, year = 2010, volume = 723, pages = {1523}, eprint = {1006.5126},
  doi = {10.1088/0004-637X/723/2/1523}
}

@ARTICLE{2015rowe,
  author = {{Rowe}, B.~T.~P. and {Jarvis}, M. and {Mandelbaum}, R. and others},
  title = "{GALSIM: The modular galaxy image simulation toolkit}",
  journal = {Astronomy and Computing}, year = 2015, volume = 10, pages = {121}, doi = {10.1016/j.ascom.2015.02.002}, eprint = {1407.7676} }

@ARTICLE{2024merlin,
  author = {{Merlin}, E. and {Santini}, P. and {Paris}, D. and others},
  title = "{ASTRODEEP-JWST: NIRCam-HST multiband photometry and redshifts for half a million sources in six extragalactic deep fields}",
  journal = {\aap}, year = 2024, volume = 691, pages = {A240}, doi = {10.1051/0004-6361/202451409}, eprint = {2409.00169} }

@ARTICLE{1999hu,
  author = {{Hu}, W.},
  title = "{Power Spectrum Tomography with Weak Lensing}",
  journal = {\apjl}, year = 1999, volume = 522, pages = {L21}, eprint = {astro-ph/9904153},
  doi = {10.1086/312210}
}

@ARTICLE{2001hoekstra,
  author = {{Hoekstra}, H.},
  title = "{The effect of distant large scale structure on weak lensing mass estimates}",
  journal = {\aap}, year = 2001, volume = 370, pages = {743}, eprint = {astro-ph/0102368},
  doi = {10.1051/0004-6361:20010293}
}

@ARTICLE{2011becker,
  author = {{Becker}, M.~R. and {Kravtsov}, A.~V.},
  title = "{On the Accuracy of Weak-lensing Cluster Mass Reconstructions}",
  journal = {\apj}, year = 2011, volume = 740, pages = {25}, eprint = {1011.1681},
  doi = {10.1088/0004-637X/740/1/25}
}

@ARTICLE{2020sunayama,
  author = {{Sunayama}, T. and {Park}, Y. and {Takada}, M. and {Kobayashi}, Y. and {Nishimichi}, T. and {Kurita}, T. and {More}, S. and {Oguri}, M. and {Osato}, K.},
  title = "{The impact of projection effects on cluster observables: stacked lensing and projected clustering}",
  journal = {\mnras}, year = 2020, volume = 496, pages = {4468}, eprint = {2002.03867},
  doi = {10.1093/mnras/staa1646}
}

@ARTICLE{2021troxel,
  author = {{Troxel}, M.~A. and {Long}, H. and {Hirata}, C.~M. and {Choi}, A. and {Jarvis}, M. and {Mandelbaum}, R. and {Wang}, K. and {Yamamoto}, M. and {Hemmati}, S. and {Capak}, P.},
  title = "{A synthetic Roman Space Telescope High-Latitude Imaging Survey: simulation suite and the impact of wavefront errors on weak gravitational lensing}",
  journal = {\mnras}, year = 2021, volume = 501, pages = {2044-2070}, doi = {10.1093/mnras/staa3658}, eprint = {1912.09481} }

@ARTICLE{2021eifler,
  author = {{Eifler}, T. and {Miyatake}, H. and {Krause}, E. and others},
  title = "{Cosmology with the Roman Space Telescope - multiprobe strategies}",
  journal = {\mnras}, year = 2021, volume = 507, pages = {1746-1761}, doi = {10.1093/mnras/stab1762}, eprint = {2004.05271} }

@ARTICLE{2026aguena,
       author = {{ACT-DES-HSC Collaboration} and {Aguena}, M. and {Aiola}, S. and {Allam}, S. and {Andrade-Oliveira}, F. and {Bacon}, D. and {Bahcall}, N. and others},
        title = "{The Atacama Cosmology Telescope: DR6 Sunyaev-Zel'dovich Selected Galaxy Clusters Catalog}",
      journal = {The Open Journal of Astrophysics},
         year = 2026,
       volume = {9},
          doi = {10.33232/001c.155863},
archivePrefix = {arXiv},
       eprint = {2507.21459},
 primaryClass = {astro-ph.CO}
}

@ARTICLE{2024wen,
       author = {{Wen}, Z.~L. and {Han}, J.~L.},
        title = "{A Catalog of 1.58 Million Clusters of Galaxies Identified from the DESI Legacy Imaging Surveys}",
      journal = {\apjs},
         year = 2024,
       volume = {272},
        pages = {39},
          doi = {10.3847/1538-4365/ad409d},
archivePrefix = {arXiv},
       eprint = {2404.02002},
 primaryClass = {astro-ph.CO}
}

@ARTICLE{2006fleenor,
       author = {{Fleenor}, Matthew C. and {Rose}, James A. and {Christiansen}, Wayne A. and {Johnston-Hollitt}, Melanie and {Hunstead}, Richard W. and {Drinkwater}, Michael J. and {Saunders}, William},
        title = "{Redshifts and Velocity Dispersions of Galaxy Clusters in the Horologium-Reticulum Supercluster}",
      journal = {\aj},
         year = 2006,
       volume = {131},
        pages = {1280-1287},
          doi = {10.1086/500197},
archivePrefix = {arXiv},
       eprint = {astro-ph/0512169},
 primaryClass = {astro-ph}
}

@ARTICLE{1989abell,
       author = {{Abell}, George O. and {Corwin}, Jr., Harold G. and {Olowin}, Ronald P.},
        title = "{A Catalog of Rich Clusters of Galaxies}",
      journal = {\apjs},
         year = 1989,
       volume = {70},
        pages = {1},
          doi = {10.1086/191333}
}

@ARTICLE{2021predehl,
       author = {{Predehl}, P. and {Andritschke}, R. and {Arefiev}, V. and {Babyshkin}, V. and {Batanov}, O. and {Becker}, W. and {B{\"o}hringer}, H. and others},
        title = "{The eROSITA X-ray telescope on SRG}",
      journal = {\aap},
         year = 2021,
       volume = {647},
        pages = {A1},
          doi = {10.1051/0004-6361/202039313},
archivePrefix = {arXiv},
       eprint = {2010.03477},
 primaryClass = {astro-ph.HE}
}

@ARTICLE{2022scaramella,
       author = {{Euclid Collaboration} and {Scaramella}, R. and {Amiaux}, J. and {Mellier}, Y. and {Burigana}, C. and {Carvalho}, C.~S. and {Cuillandre}, J.-C. and others},
        title = "{Euclid preparation. I. The Euclid Wide Survey}",
      journal = {\aap},
         year = 2022,
       volume = {662},
        pages = {A112},
          doi = {10.1051/0004-6361/202141938},
archivePrefix = {arXiv},
       eprint = {2108.01201},
 primaryClass = {astro-ph.CO}
}

@ARTICLE{2026aussel,
       author = {{Euclid Collaboration} and {Aussel}, H.},
        title = "{Euclid First Data Release 1 (DR1) - Data release overview}",
      journal = {arXiv e-prints},
         year = 2026,
          eid = {arXiv:2611.16510},
        pages = {arXiv:2611.16510},
archivePrefix = {arXiv},
       eprint = {2611.16510},
 primaryClass = {astro-ph.CO}
}

@ARTICLE{2026kummel,
       author = {{Euclid Collaboration} and {K{\"u}mmel}, M. and {Romelli}, E. and {Gracia-Carpio}, J. and {Hern{\'a}ndez Lang}, D. and {Merlin}, E. and {Caro}, F. and others},
        title = "{Euclid Data Release 1 (DR1): The MERge processing}",
      journal = {arXiv e-prints},
         year = 2026,
          eid = {arXiv:2611.17832},
        pages = {arXiv:2611.17832},
archivePrefix = {arXiv},
       eprint = {2611.17832},
 primaryClass = {astro-ph.IM}
}

@ARTICLE{2026hartley,
       author = {{Euclid Collaboration} and {Hartley}, W.~G. and {Paltani}, S. and {Dubath}, F. and {Tucci}, M. and {Enia}, A. and {Bolzonella}, M. and others},
        title = "{Euclid Data Release 1 (DR1): Photometric-redshift pipeline overview and validation}",
      journal = {arXiv e-prints},
         year = 2026,
          eid = {arXiv:2611.15987},
        pages = {arXiv:2611.15987},
archivePrefix = {arXiv},
       eprint = {2611.15987},
 primaryClass = {astro-ph.CO}
}

@MISC{2026esa,
       author = {{European Space Agency} and {Euclid Consortium}},
        title = "{Euclid Data Release (DR1)}",
    publisher = {European Space Agency},
         year = 2026,
          doi = {10.57780/esa-d079c51}
}

@ARTICLE{2025rotac,
       author = {{Roman Observations Time Allocation Committee} and {Core Community Survey Definition Committees}},
        title = "{Roman Observations Time Allocation Committee: Final Report and Recommendations}",
      journal = {arXiv e-prints},
         year = 2025,
          eid = {arXiv:2505.10574},
        pages = {arXiv:2505.10574},
archivePrefix = {arXiv},
       eprint = {2505.10574},
 primaryClass = {astro-ph.IM}
}

@ARTICLE{2026eisenstein,
       author = {{Eisenstein}, Daniel J. and {Willott}, Chris and {Alberts}, Stacey and {Arribas}, Santiago and {Bonaventura}, Nina and {Bunker}, Andrew J. and {Cameron}, Alex J. and others},
        title = "{Overview of the JWST Advanced Deep Extragalactic Survey (JADES)}",
      journal = {\apjs},
         year = 2026,
       volume = {283},
        pages = {6},
          doi = {10.3847/1538-4365/ae3163},
archivePrefix = {arXiv},
       eprint = {2306.02465},
 primaryClass = {astro-ph.GA}
}

@ARTICLE{2004giavalisco,
       author = {{Giavalisco}, M. and {Ferguson}, H.~C. and {Koekemoer}, A.~M. and {Dickinson}, M. and {Alexander}, D.~M. and {Bauer}, F.~E. and {Bergeron}, J. and others},
        title = "{The Great Observatories Origins Deep Survey: Initial Results from Optical and Near-Infrared Imaging}",
      journal = {\apjl},
         year = 2004,
       volume = {600},
        pages = {L93-L98},
          doi = {10.1086/379232},
archivePrefix = {arXiv},
       eprint = {astro-ph/0309105},
 primaryClass = {astro-ph}
}

@ARTICLE{2001bartelmann,
       author = {{Bartelmann}, Matthias and {Schneider}, Peter},
        title = "{Weak gravitational lensing}",
      journal = {\physrep},
         year = 2001,
       volume = {340},
        pages = {291-472},
          doi = {10.1016/S0370-1573(00)00082-X},
archivePrefix = {arXiv},
       eprint = {astro-ph/9912508},
 primaryClass = {astro-ph}
}

@ARTICLE{1997fischer,
       author = {{Fischer}, Philippe and {Tyson}, J. Anthony},
        title = "{The Mass Distribution of the Most Luminous X-Ray Cluster RXJ 1347.5-1145 From Gravitational Lensing}",
      journal = {\aj},
         year = 1997,
       volume = {114},
        pages = {14},
          doi = {10.1086/118447},
archivePrefix = {arXiv},
       eprint = {astro-ph/9703189},
 primaryClass = {astro-ph}
}

@ARTICLE{2004taylor,
       author = {{Taylor}, A.~N. and {Bacon}, D.~J. and {Gray}, M.~E. and {Wolf}, C. and {Meisenheimer}, K. and {Dye}, S. and {Borch}, A. and others},
        title = "{Mapping the 3D dark matter with weak lensing in COMBO-17}",
      journal = {\mnras},
         year = 2004,
       volume = {353},
        pages = {1176-1196},
          doi = {10.1111/j.1365-2966.2004.08138.x},
archivePrefix = {arXiv},
       eprint = {astro-ph/0402095},
 primaryClass = {astro-ph}
}

@ARTICLE{2018lee,
       author = {{Lee}, Bomee and {Chary}, Ranga-Ram and {Wright}, Edward L.},
        title = "{Galaxy Ellipticity Measurements in the Near-infrared for Weak Lensing}",
      journal = {\apj},
         year = 2018,
       volume = {866},
        pages = {157},
          doi = {10.3847/1538-4357/aadfd7},
archivePrefix = {arXiv},
       eprint = {1808.05223},
 primaryClass = {astro-ph.GA}
}

@ARTICLE{2018schrabback,
       author = {{Schrabback}, Tim and {Schirmer}, Mischa and {van der Burg}, Remco F.~J. and {Hoekstra}, Henk and {Buddendiek}, Axel and {Applegate}, Douglas and {Brada{\v{c}}}, Maru{\v{s}}a and others},
        title = "{Precise weak lensing constraints from deep high-resolution K$_{\rm s}$ images: VLT/HAWK-I analysis of the super-massive galaxy cluster RCS2 J232727.7-020437 at z = 0.70}",
      journal = {\aap},
         year = 2018,
       volume = {610},
        pages = {A85},
          doi = {10.1051/0004-6361/201731730},
archivePrefix = {arXiv},
       eprint = {1711.00475},
 primaryClass = {astro-ph.CO}
}

@MISC{2026romancal,
       author = {{Graham}, Brett and {Huwe}, Paul and {Schlafly}, Eddie and {Burnett}, Zach and others},
        title = "{spacetelescope/romancal: romancal 1.2.0 (27Q1\_B24)}",
    publisher = {Zenodo},
      version = {1.2.0},
         year = 2026,
          doi = {10.5281/zenodo.24117828}
}

@ARTICLE{2013astropy,
       author = {{Astropy Collaboration} and {Robitaille}, Thomas P. and {Tollerud}, Erik J. and {Greenfield}, Perry and {Droettboom}, Michael and {Bray}, Erik and {Aldcroft}, Tom and others},
        title = "{Astropy: A community Python package for astronomy}",
      journal = {\aap},
         year = 2013,
       volume = {558},
        pages = {A33},
          doi = {10.1051/0004-6361/201322068},
archivePrefix = {arXiv},
       eprint = {1307.6212},
 primaryClass = {astro-ph.IM}
}

@ARTICLE{2018astropy,
       author = {{Astropy Collaboration} and {Price-Whelan}, A.~M. and {Sip{\H{o}}cz}, B.~M. and {G{\"u}nther}, H.~M. and {Lim}, P.~L. and {Crawford}, S.~M. and {Conseil}, S. and others},
        title = "{The Astropy Project: Building an Open-science Project and Status of the v2.0 Core Package}",
      journal = {\aj},
         year = 2018,
       volume = {156},
        pages = {123},
          doi = {10.3847/1538-3881/aabc4f},
archivePrefix = {arXiv},
       eprint = {1801.02634},
 primaryClass = {astro-ph.IM}
}

@ARTICLE{2020harris,
       author = {{Harris}, Charles R. and {Millman}, K. Jarrod and {van der Walt}, St{\'e}fan J. and {Gommers}, Ralf and {Virtanen}, Pauli and {Cournapeau}, David and {Wieser}, Eric and others},
        title = "{Array programming with NumPy}",
      journal = {\nat},
         year = 2020,
       volume = {585},
        pages = {357-362},
          doi = {10.1038/s41586-020-2649-2},
archivePrefix = {arXiv},
       eprint = {2006.10256},
 primaryClass = {cs.MS}
}

@ARTICLE{2020virtanen,
       author = {{Virtanen}, Pauli and {Gommers}, Ralf and {Oliphant}, Travis E. and {Haberland}, Matt and {Reddy}, Tyler and {Cournapeau}, David and {Burovski}, Evgeni and others},
        title = "{SciPy 1.0: fundamental algorithms for scientific computing in Python}",
      journal = {Nature Methods},
         year = 2020,
       volume = {17},
        pages = {261-272},
          doi = {10.1038/s41592-019-0686-2},
archivePrefix = {arXiv},
       eprint = {1907.10121},
 primaryClass = {cs.MS}
}

@ARTICLE{2007hunter,
       author = {{Hunter}, John D.},
        title = "{Matplotlib: A 2D Graphics Environment}",
      journal = {Computing in Science and Engineering},
         year = 2007,
       volume = {9},
        pages = {90-95},
          doi = {10.1109/MCSE.2007.55}
}

@MISC{2020robitaille,
       author = {{Robitaille}, Thomas and {Deil}, Christoph and {Ginsburg}, Adam},
        title = "{reproject: Python-based astronomical image reprojection}",
    publisher = {Astrophysics Source Code Library, record ascl:2011.023},
         year = 2020
}

@ARTICLE{2019ivezic,
       author = {{Ivezi{\'c}}, {\v{Z}}eljko and {Kahn}, Steven M. and {Tyson}, J. Anthony and {Abel}, Bob and {Acosta}, Emily and {Allsman}, Robyn and {Alonso}, David and others},
        title = "{LSST: From Science Drivers to Reference Design and Anticipated Data Products}",
      journal = {\apj},
         year = 2019,
       volume = {873},
        pages = {111},
          doi = {10.3847/1538-4357/ab042c},
archivePrefix = {arXiv},
       eprint = {0805.2366},
 primaryClass = {astro-ph}
}

@ARTICLE{2016barbary,
       author = {{Barbary}, Kyle},
        title = "{SEP: Source Extractor as a library}",
      journal = {The Journal of Open Source Software},
         year = 2016,
       volume = {1},
        pages = {58},
          doi = {10.21105/joss.00058}
}

@ARTICLE{2020umetsu,
       author = {{Umetsu}, Keiichi},
        title = "{Cluster-galaxy weak lensing}",
      journal = {\aapr},
         year = 2020,
       volume = {28},
        pages = {7},
          doi = {10.1007/s00159-020-00129-w},
archivePrefix = {arXiv},
       eprint = {2007.00506},
 primaryClass = {astro-ph.CO}
}

@ARTICLE{2007martini,
       author = {{Martini}, P. and {Mulchaey}, J.~S. and {Kelson}, D.~D.},
        title = "{The Distribution of Active Galactic Nuclei in Clusters of Galaxies}",
      journal = {\apj},
         year = 2007,
       volume = {664},
        pages = {761},
          doi = {10.1086/519158}
}

@ARTICLE{2003smith,
       author = {{Smith}, Russell J.},
        title = "{X-ray emission properties of galaxies in Abell 3128}",
      journal = {\mnras},
         year = 2003,
       volume = {344},
        pages = {L17-L21},
          doi = {10.1046/j.1365-8711.2003.06963.x},
       eprint = {astro-ph/0307294},
archivePrefix = {arXiv}
}

@ARTICLE{2023afinner,
       author = {{Finner}, Kyle and {Faisst}, Andreas and {Chary}, Ranga-Ram and {Jee}, M. James},
        title = "{The First Weak-lensing Analysis with the James Webb Space Telescope: SMACS J0723.3-7327}",
      journal = {\apj},
         year = 2023,
        month = aug,
       volume = {953},
          eid = {102},
        pages = {102},
          doi = {10.3847/1538-4357/ace1e6},
archivePrefix = {arXiv},
       eprint = {2304.02054},
 primaryClass = {astro-ph.GA}
}

@ARTICLE{2026finner,
       author = {{Finner}, Kyle and {Lee}, Bomee and {Chary}, Ranga-Ram and {Congedo}, Giuseppe and {HyeongHan}, Kim and {Jee}, M. James and {Taylor}, Peter},
        title = "{Near-IR Weak-lensing (NIRWL) Measurements in the CANDELS Fields. II. Mass Mapping and Overdensity Characterization}",
      journal = {arXiv e-prints},
         year = 2026,
        month = may,
          eid = {arXiv:2605.15264},
        pages = {arXiv:2605.15264},
archivePrefix = {arXiv},
       eprint = {2605.15264},
 primaryClass = {astro-ph.GA}
}
\bibliographystyle{aasjournalv7}

\end{document}